\documentclass[10pt,twocolumn,letterpaper]{article}

\usepackage[letterpaper,left=0.70in,right=0.70in,top=0.72in,bottom=0.90in,columnsep=0.24in]{geometry}
\usepackage{times}
\usepackage{microtype}
\usepackage{amsmath,amssymb}
\usepackage{graphicx}
\usepackage[table]{xcolor}
\usepackage{array,booktabs,multirow,tabularx,makecell}
\usepackage{pifont}
\usepackage{stfloats}
\usepackage[authoryear,round]{natbib}
\usepackage{xurl}
\usepackage[colorlinks=true,linkcolor=black,citecolor=blue!45!black,urlcolor=blue!55!black]{hyperref}
\usepackage[font=small,labelfont=bf]{caption}

\providecommand{\cmark}{\ding{51}}
\providecommand{\xmark}{\ding{55}}
\graphicspath{{figures/}{../manuscript/figures/}}
\renewcommand{\arraystretch}{1.08}
\title{\bfseries DeDP-KD: Decoupled Prompting for Robust Glioma Segmentation with Missing MRI Sequences}

\author{
Hongzhao Chen$^{1,*}$, Hexiao Ding$^{1,*}$, Jing Lan$^{1,*}$, Yufeng Jiang$^{1}$, Yunlin Mao$^{1}$\\[4pt]
Jing Wang$^{1}$, Peilin Wang$^{1}$, Zhichun Li$^{1}$, Nga Chun Ng$^{1,2}$, Gwing Kei Yip$^{1,3}$\\[4pt]
Kate Inyoung Oh$^{1}$, Liang-Ting Lin$^{1}$, Jing Cai$^{1}$, Jung Sun Yoo$^{1}$\\[6pt] % 作者与机构之间加一点间距
\textsuperscript{1} Department of Health Technology and Informatics,\\
The Hong Kong Polytechnic University, Hong Kong SAR, China\\[2pt]
\textsuperscript{2} Department of Nuclear Medicine and PET,\\
Hong Kong Sanatorium and Hospital, Hong Kong SAR, China\\[2pt]
\textsuperscript{3} Department of Diagnostic and Interventional Radiology, Nuclear Medicine Unit,\\
Queen Elizabeth Hospital, Hong Kong SAR, China\\[4pt]
\textsuperscript{*} These authors contributed equally to this work.
}
\date{}

\begin{document}
\maketitle

\begin{abstract}
Multimodal MRI guides adult diffuse glioma care, but examinations may omit sequences. Infiltrative growth and heterogeneous compartments make tumour extent difficult to define. Reliable segmentation of whole tumour, tumour core and enhancing tumour supports surgical planning, radiotherapy target delineation and longitudinal assessment. DeDP-KD is a training strategy for existing transformer-based segmenters, using one backbone across 15 acquisition states with shared and state-specific prompts and response distillation from a complete-input teacher. Across held-out cases from BraTS 2015, 2018 and 2020 training sets with sequence deletion, DeDP-KD achieved the highest mean Dice. On BraTS 2020, DeDP-KD with Swin UNETR achieved 79.10\% mean Dice across 15 states and three regions. The complete DeDP-KD configuration increased UNETR mean Dice from 69.52\% to 76.98\%. DeDP-KD segmented all three regions without contrast-enhanced T1, motivating prospective evaluation of contrast-sparing surveillance. The strategy provides a framework for multimodal segmentation across diseases and imaging modalities with missing inputs. Our code is available at \href{https://github.com/Kinetics-JOJO/DeDP-KD}{https://github.com/Kinetics-JOJO/DeDP-KD}.
\end{abstract}


\section{Introduction}

Adult diffuse gliomas infiltrate surrounding brain and exhibit marked spatial heterogeneity \citep{weller2021eano}. In glioblastoma, viable tumour cells extend beyond regions of contrast enhancement into brain tissue that does not visibly enhance \citep{gill2014mri}. Glioblastoma is highly aggressive and commonly recurs after surgery and chemoradiotherapy \citep{weller2021eano,goldbrunner2026eans}. Its diffuse growth makes surgery a balance between maximal tumour removal and preservation of neurological function. Current guidelines recommend maximal safe resection followed by postoperative MRI to determine residual tumour volume and extent of resection \citep{weller2021eano,goldbrunner2026eans}. Reliable preoperative segmentation provides reproducible delineation for operative planning, neuronavigation and selection of tissue sampling sites \citep{weller2021eano,goldbrunner2026eans,gill2014mri}. Spatial accuracy is particularly important near eloquent cortex or major white matter tracts, where lesion location relative to functional anatomy shapes the operative approach \citep{goldbrunner2026eans}.

Segmentation also provides quantitative measurements for postoperative assessment, radiotherapy planning and longitudinal response assessment. For postoperative radiotherapy in glioblastoma, the resection cavity and residual enhancing tumour define the gross tumour volume. A prescribed margin is then added and adjusted for anatomical barriers to form the clinical target volume \citep{niyazi2023estro}. On serial MRI, consistent delineation supports volumetric assessment under RANO 2.0 when the measurement approach is specified in advance \citep{wen2023rano2}. These applications depend on reproducible estimates of both lesion volume and spatial extent. Precise delineation is particularly difficult for small or fragmented residual lesions, for which interobserver agreement in spatial overlap is reduced \citep{visser2019interrater}.

Adult diffuse gliomas are classified and graded by integrated histological and molecular criteria, whereas MRI segmentation quantifies their radiographic extent \citep{weller2021eano}. In the Brain Tumor Segmentation (BraTS) convention, enhancing tumour (ET) comprises regions showing enhancement on postcontrast T1 MRI (T1ce) \citep{bakas2017tcga}. Contrast enhancement reflects increased vascular permeability in tumour tissue \citep{upadhyay2011conventional}. ET therefore provides an imaging measure of residual enhancing tumour and supports radiotherapy targeting and serial assessment of enhancing disease \citep{goldbrunner2026eans,niyazi2023estro,wen2023rano2}. Tumour core (TC) combines ET with necrotic and nonenhancing core tissue \citep{bakas2017tcga}. Whole tumour (WT) comprises TC and the surrounding abnormality visible on T2 and FLAIR \citep{bakas2017tcga}. In IDH-mutant gliomas with little or no enhancement, serial assessment relies mainly on T2 and FLAIR abnormalities \citep{wen2023rano2}. In glioblastoma, these MRI regions contain varying mixtures of viable tumour, necrosis, infiltrated brain and vasogenic oedema \citep{gill2014mri}. The overlap of these tissue components produces gradual transitions, and the apparent boundary of each region varies with image contrast \citep{bakas2017tcga,upadhyay2011conventional}. These factors make precise delineation difficult and link the interpretation of each region to the available MRI contrasts.

BraTS provides expert annotations of WT, TC and ET for automated glioma segmentation \citep{bakas2017tcga}. An acquisition state denotes the subset of MRI sequences available for an examination. Native T1, T1ce, T2 and FLAIR yield fifteen possible acquisition states when at least one sequence is available. Native T1 provides anatomical information, whereas T1ce provides the defining contrast for ET. T2 and FLAIR are sensitive to abnormalities associated with increased tissue water \citep{upadhyay2011conventional,wen2023rano2}. When T1ce is unavailable, the extent of ET must be inferred from the remaining sequences. Deep learning studies have examined synthesis of virtual postcontrast images from noncontrast MRI \citep{murugesan2024synthesizing}. Reliable ET prediction from native T1, T2 and FLAIR could support surveillance with reduced contrast administration and cumulative gadolinium exposure \citep{wamelink2024brain}. Contrast administration also requires individual safety assessment, particularly in patients with kidney disease \citep{weinreb2021gadolinium}. More broadly, clinical MRI examinations vary in image quality and sequence availability across centres \citep{pemberton2023realworld}. Protocol variation, incomplete acquisitions and contraindications to contrast administration can each result in missing sequences \citep{pemberton2023realworld,weinreb2021gadolinium}.

\begin{figure*}[!t]
    \centering
    \includegraphics[width=\textwidth]{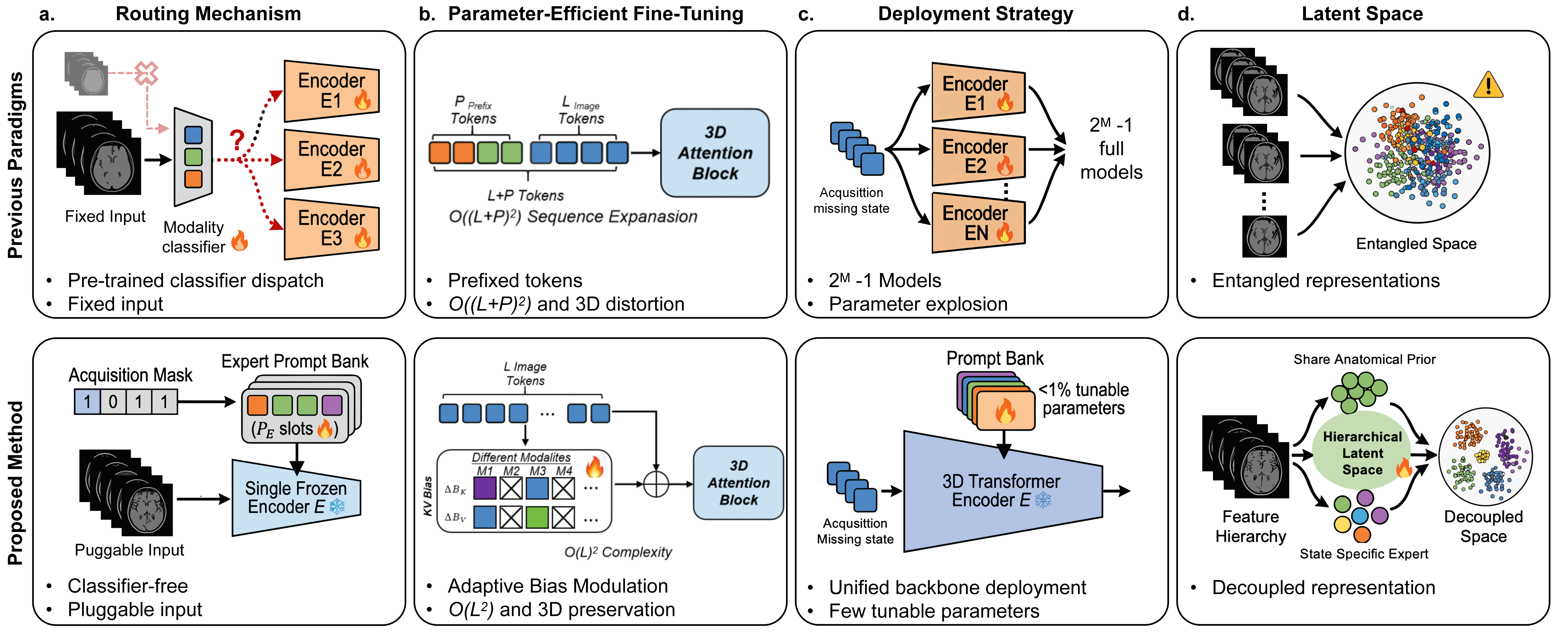}
    \caption{\textbf{Design rationale for glioma segmentation with missing MRI sequences.}
    DeDP-KD conditions one shared student model on the MRI sequences available for each examination.
    \textbf{a. Acquisition state conditioning.}
    Hard routing predicts the acquisition state with a classifier and selects a specialist encoder. DeDP-KD instead uses the known acquisition mask to select the corresponding Expert Prompt for one shared encoder.
    \textbf{b. Prompt injection.}
    Concatenated prompt tokens lengthen the attention context and introduce tokens that do not correspond to image locations. Adaptive Bias Modulation adds prompt-derived biases to the key and value projection inputs while retaining the original image tokens. The query and residual pathways remain unchanged, and the spatial token grid is preserved.
    \textbf{c. Shared model deployment.}
    Maintaining a separate specialist model for each acquisition state creates multiple model versions that require training, validation and maintenance. One shared student model with an Expert Prompt bank covers all fifteen BraTS acquisition states in one deployment.
    \textbf{d. Hierarchical representation.}
    Anatomical information is shared across acquisition states, whereas tumour evidence depends on the available MRI contrasts. General Prompts condition shallow layers, and Expert Prompts selected according to the available sequences condition deeper layers, combining shared anatomical information with tumour evidence specific to each acquisition state.}
    \label{fig:Motivation}
\end{figure*}

These variations create both a prediction challenge and a deployment challenge. Maintaining a separate model for each acquisition state increases the burden of training, validation, storage, version control and maintenance. A practical system should therefore condition one segmentation model on the available sequences while retaining the same WT, TC and ET definitions. This setting imposes two linked design requirements. The model must retain anatomical information shared across acquisition states while adapting regional predictions to the contrasts that remain available. The conditioning mechanism must also preserve the spatial correspondence between image tokens and output voxels needed for volumetric delineation. The design rationale is summarised in Fig.~\ref{fig:Motivation}. We address these requirements by investigating how shared and acquisition-specific conditioning can be distributed across the depth of a single Transformer segmenter.

We develop \textbf{De}coupled \textbf{D}ual \textbf{P}rompting and \textbf{K}nowledge \textbf{D}istillation (DeDP-KD) as a training strategy that can be integrated with existing Transformer segmenters. The observed acquisition state conditions the student. A teacher receiving complete inputs provides response targets, while auxiliary regional supervision guides student training. The teacher and student pathways are shown in Fig.~\ref{fig:overall_framework}. We evaluate the strategy under simulated sequence deletion, including T1ce omission as a setting relevant to prospective evaluation of surveillance with reduced gadolinium exposure \citep{wamelink2024brain}. The contributions of this work are fourfold.

\begin{itemize}
    \item We adapt depth-decoupled prompting to segmentation, using General Prompts in earlier encoder layers and acquisition-specific Expert Prompts in deeper layers. 
    \item We train with complete-input teacher response distillation and direct auxiliary WT, TC and ET supervision, while inference requires only the student and its common segmentation head.
    \item We evaluated DeDP-KD with UNETR and Swin UNETR on BraTS 2015, 2018 and 2020 across all fifteen acquisition states, with comprehensive component and depth ablations.
    \item We develop a unified segmentation strategy in which a single student model adapts to real-world scenarios involving missing MRI sequences.
\end{itemize}

% The contributions of this work are fourfold.
% \begin{itemize}
%     \item We develop a unified segmentation strategy in which one student model uses the observed acquisition state to handle all fifteen combinations of available MRI sequences. The model retains the same WT, TC and ET definitions across states, reducing the need to maintain separate models for individual sequence subsets.
%     \item We adapt depth-decoupled prompting to volumetric segmentation, using General Prompts in earlier encoder layers and acquisition-specific Expert Prompts in deeper layers. Adaptive Bias Modulation injects the prompts into existing image tokens, preserving their number and spatial arrangement for voxel-wise decoding.
%     \item We combine response distillation from a complete-input teacher with direct auxiliary supervision of WT, TC and ET. Both mechanisms guide the shared student during training, while inference requires only the student and its common segmentation head.
%     \item We evaluate DeDP-KD with UNETR and Swin UNETR across BraTS 2015, 2018 and 2020, using all fifteen acquisition states generated from internally held-out cases. Component and depth ablations examine the roles of prompt allocation, response distillation and regional supervision under controlled sequence deletion.
% \end{itemize}

\section{Related work}
\label{sec:related}
\subsection{Complete-input multimodal segmentation}

The BraTS benchmark established a common multimodal MRI protocol and WT, TC and ET evaluation targets for automated brain tumour segmentation \citep{menze2015brats,bakas2018identifying}. Models built around this protocol combine complementary information from T1, T1ce, T2 and FLAIR, usually assuming that all four sequences are available. Transformer segmenters represent volumetric images as patch sequences and use self-attention to model spatial context before decoding voxel-wise predictions. UNETR combines a Transformer encoder with multi-resolution skip connections, whereas Swin UNETR uses a hierarchical shifted-window encoder for 3D brain tumour segmentation \citep{hatamizadeh2022unetr,hatamizadeh2021swin}. Lightweight architectures address computational demands through alternative designs, including hierarchical decoupled and dilated convolutions with cascaded attention to WT, TC and ET \citep{liu2023adhdc}. These architectures provide complementary choices for volumetric segmentation, but handling incomplete examinations requires an additional mechanism for variable sequence availability.

\subsection{Incomplete multimodal MRI segmentation}

Methods for incomplete multimodal MRI segmentation compensate for unavailable sequences by reconstructing missing images or representations, fusing observed modalities, or transferring information through supervised learning. These mechanisms often coexist but differ in how missing information enters prediction. Reconstruction estimates a surrogate contrast, whereas direct fusion extracts segmentation features from observed sequences. U-HVED embeds observed modalities in a shared variational representation for missing-modality generation and tumour segmentation \citep{dorent2019hetero}. Robust multimodal segmentation separates modality-specific appearance from modality-invariant content and combines reconstruction with gated fusion to learn segmentation representations \citep{chen2019robust}. A recent approach uses generative reconstruction for pretraining before deploying a lightweight multi-encoder segmentation network with incomplete inputs \citep{zhang2025generative}. Completion can support segmentation during inference or pretraining, while synthesis at inference makes fidelity and computational cost part of the pipeline. 

HeMIS learns modality embeddings and aggregates those available, allowing arbitrary subsets without a separate imputation model. ShaSpec separates shared and modality-specific features, combines them through residual fusion, and uses alignment and domain-related objectives for dedicated and non-dedicated missing-modality settings \citep{havaei2016hemis,wang2023multi}. RFNet makes fusion region-aware and adds modality-specific segmentation regularisation because contrasts contribute differently to WT, TC and ET \citep{ding2021rfnet}. Modality-adaptive Feature Interaction (MFI) uses a multimodal code to adapt feature interaction to the observed missing-modality pattern \citep{zhao2022mafi}. The multimodal Transformer mmFormer combines modality-specific encoders, intra-modal context modelling and inter-modal attention with auxiliary regularisation for incomplete combinations \citep{zhang2022mmformer}. Together, these mechanisms combine observed evidence through statistical aggregation, shared and specific feature modelling, regional weighting and cross-modal attention, making fusion central when MRI contrasts vary between examinations. 

Knowledge transfer addresses missing modalities through training supervision. M3AE masks modalities and image patches during pretraining, uses model inversion to obtain a representative complete-modal image, and applies self-distillation during supervised fine-tuning \citep{liu2023m3ae}. Category-aware group self-support learning organises modality predictions into WT, TC and ET groups, with selected group leaders providing shared learning targets \citep{qiu2023gss}. MMANet uses a complete-input teacher and a regularisation network to guide a deployment network, with margin-aware distillation weighting uncertain samples and modality-aware regularisation targeting weak modality combinations. AdaMM combines adapter banks, graph-guided refinement and bi-bottleneck distillation to transfer structural and textural information, while lesion-presence guidance improves reliability \citep{wei2023mmanet,zhu2026adamm}. A hierarchical framework groups teacher and student modalities by tumour-related characteristics and transfers guidance through modality enhancement and adaptive cross-modal fusion \citep{zhou2026hierarchical}. These methods differ in the source and granularity of supervision, with reconstruction targets, predictions from other modality branches and complete-input teacher responses imposing distinct constraints on the student.

\subsection{Prompt-based state conditioning}

Prompting provides a compact mechanism for conditioning a segmentation network on sequence availability or information inferred from the observed modalities. MAVP derives prompts from a modality-state classifier and applies them through lightweight adapters for intra-modal extraction and inter-modal fusion in a frozen encoder. MIFPN instead constructs prompts from modality-invariant features, retains modality-specific information and uses modality-aware masks and selection to regulate shallow feature fusion \citep{qiu2023modal,diao2025mifpn}. MCL uses modality-complementary prompts for feature completion, translating information from available modalities towards missing ones and combining candidate completions with uncertainty-aware weights \citep{zhu2026mcl}. Low-Rank and Synergy Prompts distinguish modality-specific prompts for intra-modal enhancement from synergy prompts for inter-modal communication \citep{li2026lowrank}. PDFormer generates modality-state-aware prompts and progressively injects them into intra-modal and inter-modal interactions. It also uses an activator generator with self-distillation to supply compensatory information when T1ce is absent \citep{mao2026pdformer}. These methods show that prompting can encode missingness, support feature completion or regulate feature interaction, depending on its content and location.

Parameter-efficient adaptation provides the broader foundation for these choices. Prompt tuning learns continuous vectors while keeping the backbone frozen, and visual prompt tuning introduces trainable prompts into vision Transformers \citep{lester2021prompt,jia2022vpt}. Adapter modules similarly add compact trainable components to an existing network. Such approaches also motivate examining how adaptation affects pretrained representations, given that full fine-tuning can distort features under distribution shift \citep{houlsby2019adapter,kumar2022finetuning}. DualPrompt separates General Prompts for task-invariant knowledge from Expert Prompts for task-specific knowledge at different depths of a frozen vision backbone \citep{wang2022dualprompt}. Prefix-Tuning adds continuous prefixes to the key and value pathways while preserving the query sequence \citep{li2021prefix}. These foundations distinguish the content of a prompt from the mechanism used to inject it. They motivate adapting shared and specialised prompts to known MRI acquisition states while preserving the image representation required for dense decoding.

\subsection{Distillation-based privileged supervision}

Knowledge distillation transfers predictive information from a teacher to a student, separating the supervision available during training from the computation required during inference \citep{hinton2015distilling}. In incomplete multimodal segmentation, a teacher receiving complete inputs can provide response targets for a student receiving only the available sequences. Direct regional supervision supplies a complementary constraint by focusing auxiliary predictions on clinically defined tumour compartments. FiLM provides a general feature-wise affine conditioning mechanism that modulates activations using an external signal \citep{perez2018film}.

\section{Methods}
\label{sec:method}

\subsection{Motivation}

Across incomplete multimodal MRI examinations, each subset of the four sequences shares the same anatomy and WT, TC and ET targets but provides different contrast evidence. Existing studies address this setting through reconstruction, adaptive fusion, prompt conditioning and knowledge transfer, and several support a single model across multiple subsets. The remaining design question is how a single Transformer segmenter should allocate conditioning that remains common across acquisition states and conditioning that adapts to the observed state, particularly across encoder depth. DeDP-KD addresses this question by using the known acquisition mask to select General Prompts and Expert Prompts. General Prompts encode conditioning shared across states, whereas Expert Prompts adapt to the contrast evidence retained in each state. Adaptive Bias Modulation applies the selected prompts to existing image tokens, while response distillation from complete inputs and regional supervision constrain the shared prediction during training. One student is optimised jointly over all fifteen acquisition states, and evaluation across these states together with controlled ablations examines the contribution of each component and the allocation of prompts across depth. This factorisation into shared prompts and prompts tailored to each state follows the organising principle of DualPrompt, which was motivated by complementary learning systems theory \citep{mcclelland1995cls,wang2022dualprompt}.

Complementary learning systems theory describes a division of labour between neocortical and hippocampal memory systems \citep{mcclelland1995cls}. The neocortical system gradually integrates structured regularities across experiences, whereas the hippocampal system rapidly encodes representations that distinguish individual experiences. DualPrompt translated this division into continual learning without rehearsal by using a General Prompt to capture knowledge shared across tasks and Expert Prompts to represent knowledge specific to each task \citep{wang2022dualprompt}. DeDP-KD transfers this organising principle from sequential task adaptation to incomplete multimodal segmentation. Here, acquisition states represent observed modality conditions rather than sequential tasks. General Prompts capture conditioning common to all states, whereas Expert Prompts encode adjustments required by the contrast evidence in each state. Joint optimisation of all fifteen states therefore retains a single shared segmenter while allowing adaptation to the available modalities.

\subsection{Benchmark cohorts and image preparation}
\label{subsec:cohorts}

We used the labelled training releases of the Multimodal Brain Tumor Segmentation Challenge (BraTS) 2015, 2018 and 2020, containing 274, 285 and 369 imaging cases, respectively \citep{menze2015brats,bakas2017tcga}. Each release was analysed separately and divided into training, validation and internally held-out test sets at a ratio of 7:1:2. The resulting split sizes were 191/28/55 cases for BraTS 2015, 199/29/57 for BraTS 2018 and 258/37/74 for BraTS 2020. Each case comprised co-registered FLAIR, T1ce, T1 and T2 volumes with a matrix size of $240\times240\times155$ voxels and $1\times1\times1$-mm isotropic spacing.

The annotation schemes were harmonised before training. In BraTS 2015, the source labels for necrotic core and non-enhancing tumour were merged into a single necrotic and non-enhancing tumour core (NCR/NET) class. In all releases, the original enhancing-tumour label 4 was remapped to the contiguous class index 3. The resulting voxel labels were 0 for background, 1 for NCR/NET, 2 for peritumoural oedema (ED) and 3 for enhancing tumour (ET).

Each MRI sequence was standardised independently within its non-zero brain mask. Training samples were random $128\times128\times128$-voxel crops. Random flips were applied independently along each spatial axis with probability 0.5. Each image channel was multiplied by a factor sampled uniformly from $[0.9,1.1]$ with probability 0.5. The teacher and student received the same augmented crop, after which unavailable student channels were zero-filled. All cases originally contained the four BraTS sequences; sequence absence was simulated and did not include natively missing or diagnostically degraded acquisitions.

\subsection{Task formulation}
\label{subsec:task_formulation}

For manuscript notation and tabular display, the MRI sequences are ordered as
\begin{equation}
\mathcal{M}=(\mathrm{FLAIR},\mathrm{T1ce},\mathrm{T1},\mathrm{T2}),
\qquad M=|\mathcal{M}|=4.
\label{eq:modality_order}
\end{equation}
For sequence $m\in\mathcal{M}$, the image volume is $\mathbf{X}_m\in\mathbb{R}^{1\times D\times H\times W}$. The acquisition-state vector
\begin{equation}
\mathbf{s}=(s_{\mathrm{FLAIR}},s_{\mathrm{T1ce}},s_{\mathrm{T1}},s_{\mathrm{T2}})
\in\mathcal{S},
\qquad
\mathcal{S}=\{0,1\}^{M}\setminus\{\mathbf{0}\},
\label{eq:state_space}
\end{equation}
records the available sequences, where $s_m=1$ denotes availability. This gives fifteen acquisition states. The released implementation stores image channels as T1, T2, T1ce and FLAIR, corresponding to indices 0--3. Named acquisition states were mapped to these indices before unavailable channels were zero-filled.

Every student input retained four channels:
\begin{equation}
\mathbf{X}^{(\mathbf{s})}_m=
\begin{cases}
\mathbf{X}_m,&s_m=1,\\
\mathbf{0},&s_m=0,
\end{cases}
\label{eq:zero_fill}
\end{equation}
where $\mathbf{0}\in\mathbb{R}^{1\times D\times H\times W}$. The harmonised reference map is $\mathbf{Y}\in\{0,1,2,3\}^{D\times H\times W}$. The BraTS evaluation regions were defined as
\begin{align}
\mathbf{Y}_{\mathrm{WT}}&=\mathbb{I}[\mathbf{Y}>0],\label{eq:wt_target}\\
\mathbf{Y}_{\mathrm{TC}}&=\mathbb{I}[\mathbf{Y}\in\{1,3\}],\label{eq:tc_target}\\
\mathbf{Y}_{\mathrm{ET}}&=\mathbb{I}[\mathbf{Y}=3],\label{eq:et_target}
\end{align}
corresponding to whole tumour (WT), tumour core (TC) and enhancing tumour (ET), respectively.

\begin{figure*}[!t]
    \centering
    \includegraphics[width=\textwidth]{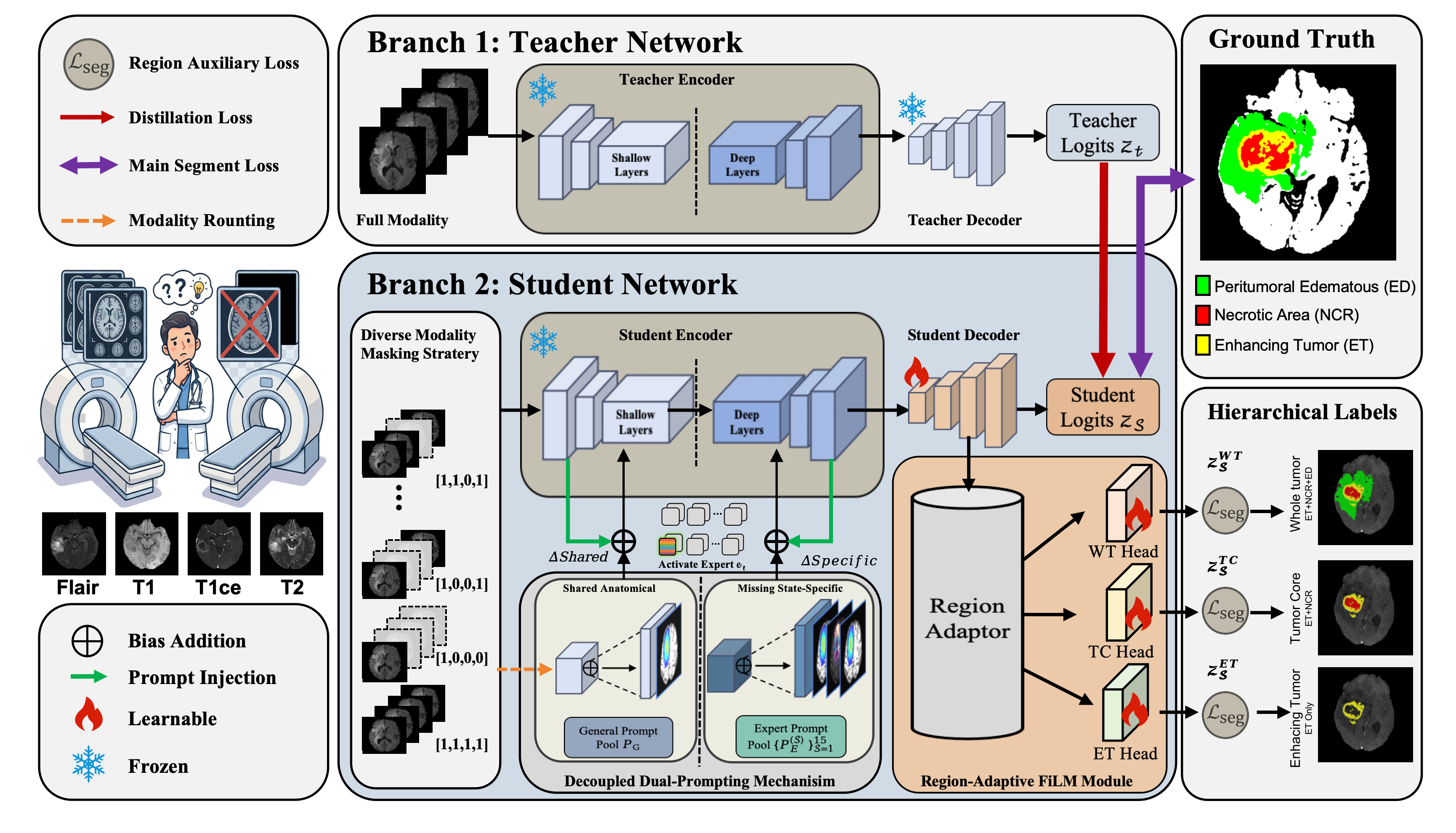}
    \caption{\textbf{Overall architecture of DeDP-KD.}
    The frozen teacher receives the complete four-sequence input and supplies logits for response distillation. The student receives a four-channel input with unavailable sequences zero-filled. General and Expert Prompts condition shallow and deep encoder blocks, respectively, through Adaptive Bias Modulation. The prompt parameters, decoder, shared multiclass head and auxiliary Region Adaptor Heads are optimised while the student encoder remains frozen. The shared multiclass head generates the inference output.}
    \label{fig:overall_framework}
\end{figure*}

\subsection{Model overview}
\label{subsec:model_overview}

DeDP-KD comprises a complete-input teacher and a state-conditioned student (Fig.~\ref{fig:overall_framework}). During training, the teacher receives all four MRI sequences and provides voxel-level soft targets. The student receives the zero-filled input $\mathbf{X}^{(\mathbf{s})}$ and combines a frozen three-dimensional Transformer encoder with a trainable decoder. General Prompts condition shallow encoder units, whereas the observed acquisition state selects an Expert Prompt for deeper units. Adaptive Bias Modulation (ABM) converts the selected prompt into a token-space bias and applies it selectively to the key and value pathways of self-attention. The query pathway, residual stream and token sequence length remain unchanged. The decoder produces spatial features, which the shared segmentation head maps to four-class logits $\mathbf{Z}_s$. Three training-only FiLM Region Adaptor heads operate directly on $\mathbf{Z}_s$ to provide auxiliary supervision for WT, TC and ET. At inference, only the shared multiclass segmentation pathway is retained.

\subsection{Complete-input teacher and state-conditioned student}
\label{subsec:teacher_student}

For each backbone, a teacher $f_t(\cdot;\theta_t)$ was trained on complete four-sequence inputs using the supervised segmentation objective. Its selected checkpoint was then frozen. For a training crop $\mathbf{X}$, the teacher produces
\begin{equation}
\mathbf{Z}_t=f_t(\mathbf{X};\theta_t),
\label{eq:teacher_logits}
\end{equation}
where $\mathbf{Z}_t\in\mathbb{R}^{B\times4\times D\times H\times W}$ denotes the teacher logits.

The student was initialised independently from the corresponding pretrained backbone. Its encoder parameters $\theta_e$ were frozen before adaptation. For acquisition state $\mathbf{s}$, the student computes
\begin{equation}
\mathbf{F}_s=D\!\left(E_{\psi}\!\left(\mathbf{X}^{(\mathbf{s})};\theta_e\right);\omega_d\right),
\qquad
\mathbf{Z}_s=g(\mathbf{F}_s;\omega_g),
\label{eq:student_features}
\end{equation}

where $E_{\psi}$ is the prompt-conditioned encoder, $D$ is the decoder and $g$ is the shared four-class segmentation head. Here, $\mathbf{F}_s$ denotes the decoder features and $\mathbf{Z}_s\in\mathbb{R}^{B\times4\times D\times H\times W}$ denotes the student logits. The Region Adaptor heads receive $\mathbf{Z}_s$, rather than $\mathbf{F}_s$. Student adaptation updates the prompt parameters $\psi$, decoder parameters $\omega_d$, segmentation-head parameters $\omega_g$ and Region Adaptor parameters $\omega_{\mathrm{RA}}$. The teacher and non-prompt encoder parameters remain fixed.

\subsection{General Prompts and Expert Prompts}
\label{sec:dual_prompting}

General Prompts condition earlier encoder units, whereas Expert Prompts condition later units. This allocation encodes the hypothesis that early conditioning should capture structure transferable across sequence subsets, while later conditioning should adapt to the evidence retained in a particular subset. Alternative shared--specific allocations were evaluated in the split-depth sensitivity analysis. During training and inference, the observed state vector provides an exact index into the Expert Prompt bank; no learned router or similarity-based prompt selection is used.

Let $u$ denote a promptable encoder unit, corresponding to a Transformer block in UNETR or a hierarchical stage in Swin UNETR. Each prompt is a matrix of $L_p$ learnable embeddings,
\begin{equation}
\mathbf{P}^{(u)}(\mathbf{s})\in\mathbb{R}^{L_p\times d_u},
\qquad L_p=5,
\label{eq:prompt_matrix}
\end{equation}
where $d_u$ is the hidden dimension of unit $u$. Let $\mathcal{U}_G$ and $\mathcal{U}_E$ denote the encoder units assigned to shared and state-specific conditioning, respectively.

\subsubsection{General Prompts}

The General Prompt family is
\begin{equation}
\mathcal{P}_G=
\left\{
\mathbf{G}^{(u)}\in\mathbb{R}^{L_p\times d_u}
\;\middle|\;
u\in\mathcal{U}_G
\right\}.
\label{eq:general_prompt}
\end{equation}
For a given encoder unit, the same General Prompt is used for every $\mathbf{s}\in\mathcal{S}$. Training samples from all acquisition states therefore update a common set of shallow conditioning parameters. In UNETR, $\mathcal{U}_G$ comprises blocks 1--6. A single matrix $\mathbf{G}$ is reused across these blocks and states, such that $\mathbf{G}^{(u)}\equiv\mathbf{G}$. In Swin UNETR, $\mathcal{U}_G$ comprises stages 1--2. A dimension-matched matrix $\mathbf{G}^{(u)}$ is maintained for each stage and shared across acquisition states.

\subsubsection{Expert Prompts}

The Expert Prompt bank is
\begin{equation}
\mathcal{P}_E=
\left\{
\mathbf{E}^{(u)}_{\mathbf{s}}\in\mathbb{R}^{L_p\times d_u}
\;\middle|\;
\mathbf{s}\in\mathcal{S},\ u\in\mathcal{U}_E
\right\}.
\label{eq:expert_prompt}
\end{equation}
For each $u\in\mathcal{U}_E$, the bank contains one prompt for every acquisition state. The prompt applied at unit $u$ is therefore
\begin{equation}
\mathbf{P}^{(u)}(\mathbf{s})=
\begin{cases}
\mathbf{G}^{(u)},&u\in\mathcal{U}_G,\\
\mathbf{E}^{(u)}_{\mathbf{s}},&u\in\mathcal{U}_E.
\end{cases}
\label{eq:prompt_select}
\end{equation}
For UNETR, $\mathcal{U}_E$ comprises blocks 7--12, and one bank of $|\mathcal{S}|=2^4-1=15$ Expert Prompt matrices is used. The matrix selected for state $\mathbf{s}$ is reused across all six deep blocks, such that $\mathbf{E}^{(u)}_{\mathbf{s}}\equiv\mathbf{E}_{\mathbf{s}}$. For Swin UNETR, $\mathcal{U}_E$ comprises stages 3--4. Each stage has its own dimension-matched bank of fifteen Expert Prompts. The selected prompt matrix is averaged to obtain the token-space bias used by ABM, as described below. The General and Expert Prompt components are denoted by $P_G$ and $P_E$, respectively, in the ablation analyses.

\subsection{Adaptive Bias Modulation}
\label{sec:abm}

\begin{figure*}[!t]
    \centering
    \includegraphics[width=1.0\textwidth]{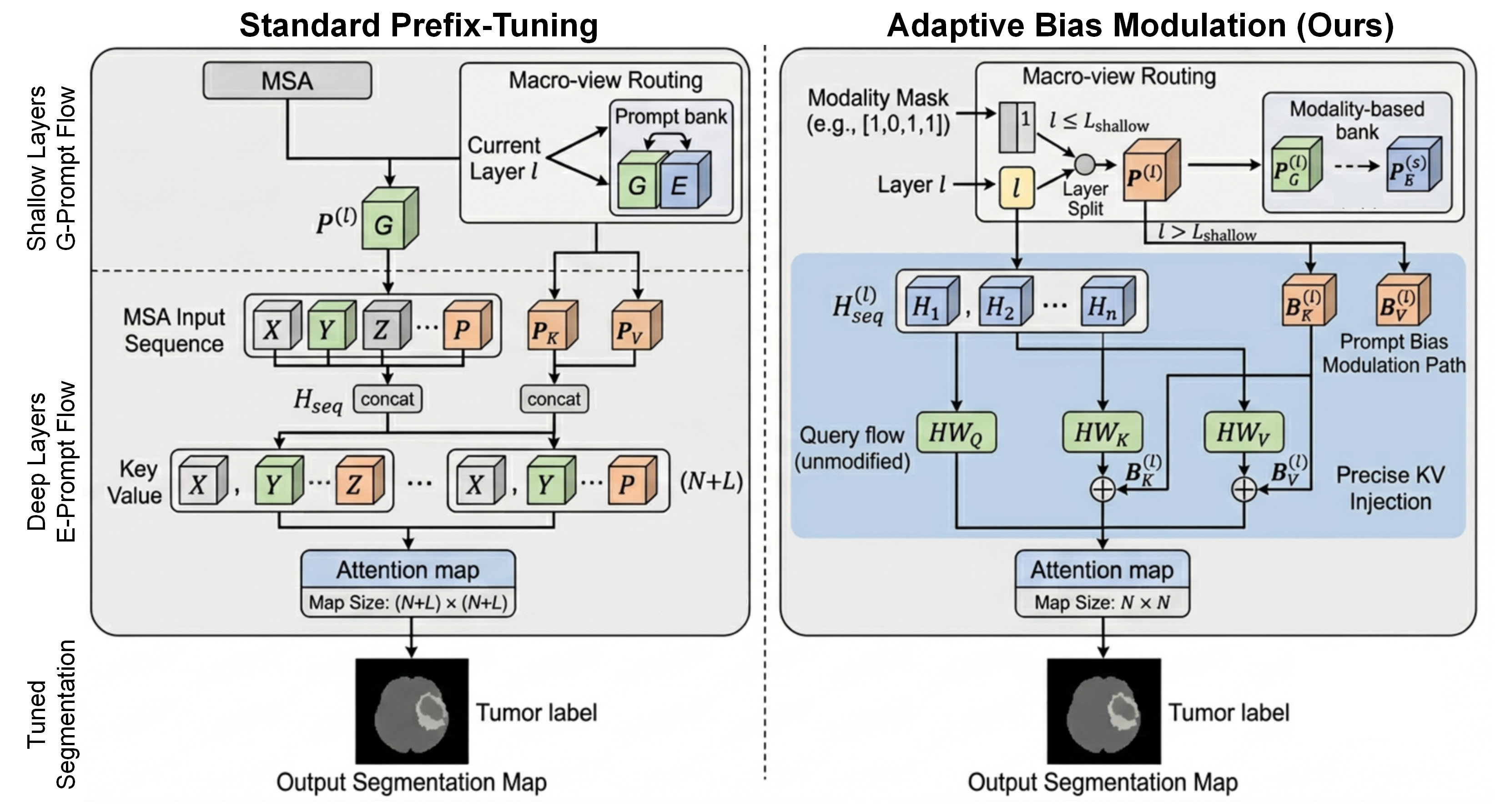}
    \caption{\textbf{Prefix tuning and Adaptive Bias Modulation.}
    \textbf{Left.} Standard prefix tuning prepends $L_p$ learnable prompt representations to the key and value sequences, increasing their length from $N$ to $N+L_p$. The query sequence retains $N$ tokens, giving an attention matrix of size $N\times(N+L_p)$.
    \textbf{Right.} ABM selects a General or Expert Prompt according to encoder depth and acquisition state, and averages its embeddings into a token-space bias. The projected forms of this bias are added selectively to the key and value features. The query and residual pathways remain unchanged, and the attention matrix retains size $N\times N$. MSA, multi-head self-attention; K/V, key and value.}
    \label{fig:Prompt}
\end{figure*}

Adaptive Bias Modulation (ABM) conditions the key and value pathways of
self-attention without adding prompt tokens (Fig.~\ref{fig:Prompt}). For
encoder unit $u$, let $\mathbf{H}^{(u)}\in\mathbb{R}^{B\times N_u\times d_u}$ denote the image-token representation immediately entering the frozen attention projections. The embeddings in the selected prompt $\mathbf{P}^{(u)}(\mathbf{s})\in\mathbb{R}^{L_p\times d_u}$ are averaged to
obtain a bias in the same token-embedding space:

\begin{equation}
\mathbf{b}^{(u)}_{\mathbf{s}}=
\frac{1}{L_p}\sum_{j=1}^{L_p}\mathbf{P}^{(u)}_j(\mathbf{s}),
\qquad
\mathbf{b}^{(u)}_{\mathbf{s}}\in\mathbb{R}^{d_u}.
\label{eq:prompt_bias}
\end{equation}

The bias is broadcast over the batch and token dimensions:
\begin{equation}
\boldsymbol{\Delta}^{(u)}_{\mathbf{s}}[i,n,:]
=
\mathbf{b}^{(u)}_{\mathbf{s}},
\qquad
\boldsymbol{\Delta}^{(u)}_{\mathbf{s}}
\in\mathbb{R}^{B\times N_u\times d_u}.
\end{equation}
The query pathway receives the unmodified token representation, whereas the
key and value pathways receive its prompt-biased copy. For attention head $a$,
\begin{equation}
\begin{aligned}
\mathbf{Q}^{(u)}_a
&=
\mathbf{H}^{(u)}\mathbf{W}^{(u)}_{Q,a},\\
\mathbf{K}^{(u)}_{\mathbf{s},a}
&=
\left(
\mathbf{H}^{(u)}+\boldsymbol{\Delta}^{(u)}_{\mathbf{s}}
\right)
\mathbf{W}^{(u)}_{K,a}
=
\mathbf{H}^{(u)}\mathbf{W}^{(u)}_{K,a}
+
\mathbf{B}^{(u)}_{K,\mathbf{s},a},\\
\mathbf{V}^{(u)}_{\mathbf{s},a}
&=
\left(
\mathbf{H}^{(u)}+\boldsymbol{\Delta}^{(u)}_{\mathbf{s}}
\right)
\mathbf{W}^{(u)}_{V,a}
=
\mathbf{H}^{(u)}\mathbf{W}^{(u)}_{V,a}
+
\mathbf{B}^{(u)}_{V,\mathbf{s},a},
\end{aligned}
\label{eq:abm}
\end{equation}
where
\begin{equation}
\mathbf{B}^{(u)}_{K,\mathbf{s},a}
=
\boldsymbol{\Delta}^{(u)}_{\mathbf{s}}
\mathbf{W}^{(u)}_{K,a},
\qquad
\mathbf{B}^{(u)}_{V,\mathbf{s},a}
=
\boldsymbol{\Delta}^{(u)}_{\mathbf{s}}
\mathbf{W}^{(u)}_{V,a}.
\end{equation}

Thus, the bias is defined in the input-token embedding space, whereas its
projected forms are added selectively to the key and value features, as shown in Fig.~\ref{fig:Prompt}. The query projection and residual stream are computed from the unmodified token representation. Unlike prefix tuning
\citep{li2021prefix}, ABM retains the original $N_u$ image tokens and the
$N_u\times N_u$ attention-map size. All encoder and attention-projection
parameters remain frozen during student adaptation.

\subsection{Auxiliary FiLM Region Adaptor heads}
\label{sec:region_adaptor}

\begin{figure*}[htbp]
    \centering
    \includegraphics[width=1.0\textwidth]{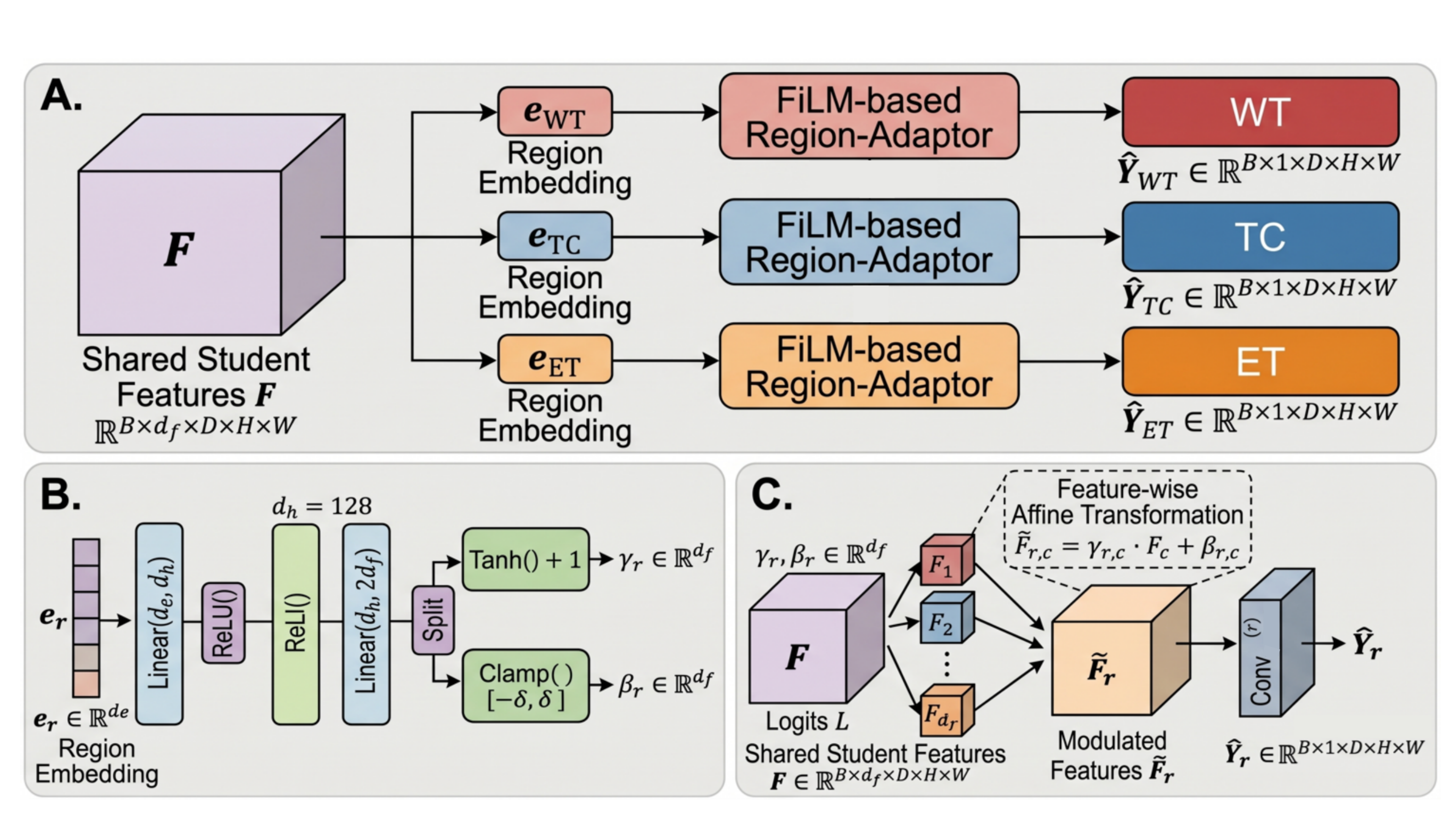}
    \caption{\textbf{Auxiliary FiLM Region Adaptor heads.}
        \textbf{A.} The shared four-class student logits $\mathbf{Z}_s\in\mathbb{R}^{B\times4\times D\times H\times W}$ are supplied to separate whole-tumour (WT), tumour-core (TC) and enhancing-tumour (ET) branches.
        \textbf{B.} Each learnable region embedding is mapped by a shared multilayer perceptron to four-element scale and shift vectors. The scale and shift parameters are bounded before modulation.
        \textbf{C.} Class-logit-channel-wise affine modulation produces region-conditioned four-class logits $\widetilde{\mathbf{Z}}_{s,r}$. A region-specific $1\times1\times1$ convolution then produces the auxiliary binary logits $\mathbf{Z}_{s,r}$. These heads provide regional supervision during training and are discarded at inference.}
    \label{fig:Region_Adaptor}
\end{figure*}

The shared segmentation head produces four-class logits $\mathbf{Z}_s\in\mathbb{R}^{B\times4\times D\times H\times W}$. WT, TC and ET are nested regions with different spatial extents and sequence dependencies. We therefore used three training-only Region Adaptor heads
(Fig.~\ref{fig:Region_Adaptor}) to provide direct region-specific
supervision in the four-class logit space. For each region $r\in\mathcal{R}=\{\mathrm{WT},\mathrm{TC},\mathrm{ET}\}$, a learnable embedding $\mathbf{e}_r\in\mathbb{R}^{128}$ is mapped by a shared two-layer multilayer perceptron $h(\cdot;\omega_h)$ with hidden width 128 and ReLU activation:

\begin{equation}
[\boldsymbol{\gamma}'_r,\boldsymbol{\beta}'_r]
=
h(\mathbf{e}_r;\omega_h),
\qquad
\boldsymbol{\gamma}'_r,\boldsymbol{\beta}'_r
\in\mathbb{R}^{4}.
\label{eq:film_params}
\end{equation}

The resulting vectors provide one scale and one shift parameter for each class-logit channel. The bounded FiLM parameters are
\begin{equation}
\begin{aligned}
\boldsymbol{\gamma}_r
&=
\mathbf{1}_4+\tanh(\boldsymbol{\gamma}'_r),\\
\boldsymbol{\beta}_r
&=
\operatorname{clip}(\boldsymbol{\beta}'_r,-5,5),\\
\widetilde{\mathbf{Z}}_{s,r}
&=
\mathbf{Z}_s\odot\boldsymbol{\gamma}_r
+\boldsymbol{\beta}_r,
\end{aligned}
\label{eq:film_apply}
\end{equation}
where the scale and shift vectors are broadcast over the batch and spatial dimensions. Therefore,
$\widetilde{\mathbf{Z}}_{s,r}\in
\mathbb{R}^{B\times4\times D\times H\times W}$.
A region-specific $1\times1\times1$ convolution maps the modulated
four-class logits to one auxiliary binary logit map:
\begin{equation}
\mathbf{Z}_{s,r}
=
q_r(\widetilde{\mathbf{Z}}_{s,r};\omega_{q,r}),
\qquad
\mathbf{Z}_{s,r}
\in\mathbb{R}^{B\times1\times D\times H\times W}.
\label{eq:region_logits}
\end{equation}

The three region embeddings share the FiLM multilayer perceptron but use independently parameterised binary projections. The complete Region Adaptor
parameter set is $\omega_{\mathrm{RA}}=
\{\omega_h,\mathbf{e}_r,\omega_{q,r}:r\in\mathcal{R}\}$.
These heads provide auxiliary supervision during training and are removed at inference.

\subsection{Training objective and optimisation}
\label{sec:training_objective}

The shared multiclass pathway was supervised with the sum of dynamically weighted cross-entropy and soft Dice losses:
\begin{equation}
\mathcal{L}_{\mathrm{seg}}=
\mathcal{L}_{\mathrm{wce}}(\mathbf{Y},\mathbf{Z}_s)+
\mathcal{L}_{\mathrm{dice}}(\mathbf{Y},\operatorname{softmax}\mathbf{Z}_s).
\label{eq:seg_loss}
\end{equation}
Cross-entropy class weights were calculated from the voxel frequencies in each minibatch and normalised to a mean of one. The Dice term was averaged over the four classes, including background, with smoothing constant $10^{-5}$ and squared prediction and target terms in the denominator.

Response distillation transferred voxel-level predictions from the complete-input teacher to the state-conditioned student \citep{hinton2015distilling}. At temperature $\tau$,
\begin{equation}
\mathbf{P}^{\tau}_t=\operatorname{softmax}(\mathbf{Z}_t/\tau),
\qquad
\mathbf{P}^{\tau}_s=\operatorname{softmax}(\mathbf{Z}_s/\tau),
\label{eq:soft_targets}
\end{equation}
and
\begin{equation}
\mathcal{L}_{\mathrm{kd}}=
\tau^2 D_{\mathrm{KL}}\!\left(\mathbf{P}^{\tau}_t\,\middle\|\,\mathbf{P}^{\tau}_s\right),
\label{eq:kd_loss}
\end{equation}
with the divergence averaged over batch, class and voxel dimensions.

For $\mathbf{P}_{s,r}=\sigma(\mathbf{Z}_{s,r})$, the auxiliary region loss was
\begin{equation}
\mathcal{L}_{\mathrm{reg}}=
\frac{1}{6}\sum_{r\in\mathcal{R}}
\left[
\mathcal{L}_{\mathrm{bdice}}
(\mathbf{Y}_r,\mathbf{P}_{s,r})
+
\mathcal{L}_{\mathrm{bce}}
(\mathbf{Y}_r,\mathbf{Z}_{s,r})
\right].
\label{eq:region_loss}
\end{equation}

The total student objective was
\begin{equation}
\mathcal{L}_{\mathrm{total}}=
\mathcal{L}_{\mathrm{seg}}+
\alpha\mathcal{L}_{\mathrm{kd}}+
\beta\mathcal{L}_{\mathrm{reg}},
\label{eq:total_loss}
\end{equation}
where $\alpha$ and $\beta$ weight the distillation and auxiliary regional
objectives, respectively. The reported configuration used $\tau=10$, $\alpha=0.4$ and $\beta=1.0$. The Region Adaptor ablation set $\beta=0$.

In unified training, one of the fifteen acquisition states was sampled uniformly for each minibatch and shared by all samples in that minibatch. The teacher received the complete input, whereas the student received the corresponding zero-filled input. The student was trained for 200 epochs with Adam ($\beta_1=0.9$, $\beta_2=0.999$), weight decay $10^{-5}$ and a batch size of two per GPU across four GPUs. The learning rate increased linearly to $2\times10^{-4}$ over the first 10 epochs and then followed cosine decay to $10^{-6}$. Gradient norms were clipped at 1.0. The random seed was 42.

\subsection{Inference and segmentation evaluation}
\label{subsec:evaluation}

Inference used the state-conditioned student alone. Each volume was evaluated with $128\times128\times128$-voxel windows, a stride of 64 voxels and 50\% overlap. Patch logits from the shared four-class head were converted to softmax probabilities. Overlapping probability maps were averaged with equal weights, and the final voxel label was obtained by argmax. The auxiliary Region Adaptor heads were not used for prediction. WT, TC and ET masks were decoded from the multiclass label map using Eqs.~\ref{eq:wt_target}--\ref{eq:et_target}. Class 3 was mapped back to the original BraTS label 4 for exported multiclass visualisations. No test-time augmentation or morphological post-processing was applied.

Dice, voxel-level sensitivity and the 95th-percentile Hausdorff distance (HD95) were calculated separately for each case, acquisition state and BraTS evaluation region. Dice was defined as
\begin{equation}
\operatorname{Dice}=\frac{2\mathrm{TP}}{2\mathrm{TP}+\mathrm{FP}+\mathrm{FN}}.
\label{eq:eval_dice}
\end{equation}
When both prediction and reference masks were empty, Dice was set to 1. HD95 was calculated in millimetres from the two surface-point sets. It was treated as undefined when either mask was empty and excluded from the corresponding HD95 mean.

For metric $d$, model $m$, region $r$ and state $s$, let $\mathcal{I}^{(d)}_{m,r,s}$ denote the cases for which that metric was defined. The state-level mean was
\begin{equation}
D_{m,r,s}=\frac{1}{|\mathcal{I}^{(d)}_{m,r,s}|}
\sum_{n\in\mathcal{I}^{(d)}_{m,r,s}}
d\!\left(\widehat{\mathbf{Y}}_{m,n,r,s},\mathbf{Y}_{n,r}\right).
\label{eq:state_metric}
\end{equation}
Metrics were then macro-averaged with equal weight across the fifteen acquisition states:
\begin{equation}
\overline{D}_{m,r}=\frac{1}{15}\sum_{s\in\mathcal{S}}D_{m,r,s}.
\label{eq:state_average}
\end{equation}
The overall Dice was the arithmetic mean of the WT, TC and ET macro-averages. In state-resolved summaries, SD denotes the sample standard deviation of the fifteen state-level means and therefore describes variation across acquisition states.

\subsection{Model characterisation}
\label{subsec:secondary_analyses}

\subsubsection{Latent representation analysis}

The latent analysis included the 74 cases in the internally held-out BraTS 2020 split. For each case, five axial tumour-containing slices were centred on the slice with the largest reference WT area, yielding 370 slice-level representations. The same slice indices were used for all acquisition states and model configurations. Features from the penultimate decoder level were globally averaged over the two spatial dimensions. A single principal component analysis (PCA) transformation was fitted to the pooled, mean-centred matrix of 5,920 representations, comprising 370 slices across 16 model--state configurations, and was applied unchanged to every panel.

The evaluated configurations were the frozen baseline, $P_G$ only, $P_E$ only and $P_G+P_E$. The displayed states were complete input, FLAIR+T1+T2, T1ce+T1 and T1-only input. Centroid displacement was measured relative to the complete-input $P_G+P_E$ representation. Association between the first principal component and three-dimensional reference WT volume was quantified with Spearman's rank correlation. The displayed 95\% covariance ellipses summarise the dispersion of the slice-level embeddings and are not confidence intervals for their centroids.

\subsubsection{Spatial and frequency-domain analysis}

For Fig.~\ref{fig:spatial_freq_analysis}, one held-out BraTS 2020 case and one axial tumour-containing slice were fixed across model variants and acquisition states. The displayed states were T1-only, FLAIR-only, FLAIR+T1 and FLAIR+T1+T2. Penultimate decoder features were extracted for the complete-input teacher, the $P_G+P_E$ student and the student without Expert Prompts. For feature tensor $\mathbf{F}\in\mathbb{R}^{d_f\times H\times W}$, the channel-wise root-mean-square spatial energy was
\begin{equation}
E_{\mathrm{spatial}}(x,y)=
\sqrt{\frac{1}{d_f}\sum_{c=1}^{d_f}F_c^2(x,y)}.
\label{eq:spatial_energy}
\end{equation}
The energy map was mean-centred, multiplied by a two-dimensional Hanning window and transformed with a centred two-dimensional Fourier transform. Power was expressed in decibels relative to the peak teacher power. Spatial and frequency residuals were absolute differences from the corresponding teacher maps, with common normalisation and display ranges across panels.

\subsubsection{Volumetric analysis}

Predicted and reference WT, TC and ET volumes were evaluated for the 74 held-out BraTS 2020 cases under complete input, FLAIR+T1+T2, T1ce-only and T1-only input. Physical volume was calculated as
\begin{equation}
V=\frac{N_{\mathrm{vox}}\Delta_x\Delta_y\Delta_z}{1000}\ \mathrm{cm}^{3},
\label{eq:physical_volume}
\end{equation}
where $N_{\mathrm{vox}}$ is the number of foreground voxels and $\Delta_x$, $\Delta_y$ and $\Delta_z$ are voxel dimensions in millimetres. Associations between predicted and reference volumes were assessed using ordinary least-squares regression, Pearson's $r$ and $R^2$. Pointwise 95\% confidence bands for the fitted mean response were estimated from 1,000 case-level bootstrap resamples.

Bland--Altman analysis used the signed difference $\Delta V_i=V_{\mathrm{pred},i}-V_{\mathrm{ref},i}$ and mean volume $V_{\mathrm{mean},i}=(V_{\mathrm{pred},i}+V_{\mathrm{ref},i})/2$. Mean bias and 95\% limits of agreement were calculated as
\begin{equation}
\overline{\Delta V}\pm1.96\,\operatorname{SD}(\Delta V).
\label{eq:limits_of_agreement}
\end{equation}
The symmetric percentage volume difference was
\begin{equation}
\Delta V_{\mathrm{sym},i}=
\begin{cases}
100\,(V_{\mathrm{pred},i}-V_{\mathrm{ref},i})/V_{\mathrm{mean},i},&V_{\mathrm{mean},i}>0,\\
0,&V_{\mathrm{pred},i}=V_{\mathrm{ref},i}=0.
\end{cases}
\label{eq:relative_diff}
\end{equation}
These analyses quantify agreement with BraTS reference-region volumes.

\subsubsection{Computational analysis}

Computational operating points were compared using the three-region mean Dice averaged across all fifteen acquisition states. Total parameter counts included all model parameters, whereas trainable parameter counts included only parameters updated during student adaptation. Inference GFLOPs for the two DeDP-KD backbones were measured for one four-channel $128\times128\times128$ input at batch size one in evaluation mode. External parameter and GFLOP values were obtained from the corresponding publications or official implementations and were interpreted descriptively.

\subsection{Statistical analysis}
\label{subsec:statistics}

The imaging case was the independent statistical unit. Acquisition states, tumour regions and slices from the same case were treated as repeated observations rather than independent samples. Two descriptive standard-deviation (SD) summaries were used. For Tables~\ref{tab:unetr_brats2015_master},~\ref{tab:unetr_brats2018_master} and~\ref{tab:unetr_brats2020_master}, each state-specific value was first averaged across test cases. The reported AVG is the unweighted mean of the fifteen state-level means, and $\mathrm{SD}_{\mathrm{state}}$ is their sample SD; it therefore describes variation across acquisition states. For Tables~\ref{tab:ablation_components_multimetric},~\ref{tab:ablation_prompt_length},~\ref{tab:ablation_stage_split} and~\ref{tab:ablation_kd}, values were first averaged within each case across the fifteen acquisition states and, for the overall summary, across WT, TC and ET. The reported mean and $\mathrm{SD}_{\mathrm{case}}$ were then calculated across the resulting case-level summaries in the BraTS 2020 test set ($n=74$); they therefore describe between-case variation.

\subsection{Implementation details}
\label{subsec:implementation}

DeDP-KD was implemented in PyTorch 2.1.0 with MONAI 1.3.0 and CUDA 12.1.1. Training and inference were performed on four NVIDIA RTX 4090 GPUs with 24\,GB memory each. We assessed compatibility with UNETR and Swin UNETR \citep{hatamizadeh2022unetr,hatamizadeh2021swin}. The encoders were initialised from model-specific pretrained weights and frozen during student adaptation. The decoder, shared segmentation head, prompt parameters and auxiliary Region Adaptor heads were trainable. Only the student was retained for inference.

\section{Results}

For each BraTS edition and backbone, missing-sequence conditions were simulated by systematically removing MRI sequences from complete cases. A single state-conditioned DeDP-KD student segmented whole tumour (WT), tumour core (TC) and enhancing tumour (ET) under all fifteen subsets of FLAIR, T1ce, T1 and T2. The framework combined a frozen complete-sequence teacher, shared General Prompts (GP) in shallow encoder blocks, acquisition-state-routed Expert Prompts (EP) in deeper blocks and training-only FiLM Region Adaptor Heads for auxiliary regional supervision (Fig.~\ref{fig:overall_framework}). We first examined state-resolved segmentation performance, followed by descriptive performance patterns across BraTS editions, component and representation analyses, volumetric agreement and computational cost.

\subsection{State-dependent segmentation performance}
\label{subsec:state_resolved_results}

On BraTS 2020, UNETR achieved state-averaged Dice scores of $86.53\%$ for whole tumour (WT), $79.27\%$ for tumour core (TC) and $65.14\%$ for enhancing tumour (ET) (Table~\ref{tab:brats2020_main}). Swin UNETR achieved corresponding scores of $88.26\%$, $81.36\%$ and $67.68\%$. Among the displayed literature-based comparators, the WT Dice average of Swin UNETR matched the LS3M result ($88.26\%$) \citep{zhang2025incomplete}, while its TC and ET averages were the highest displayed values in Table~\ref{tab:brats2020_main}. 

Performance varied across acquisition states and tumour regions. With Swin UNETR, T1ce-only input achieved an ET Dice of $83.59\%$, whereas FLAIR-only, T1-only and T2-only inputs yielded $46.08\%$, $38.58\%$ and $42.09\%$, respectively. The same T1ce-only state produced TC and WT Dice values of $84.86\%$ and $79.26\%$. In contrast, WT segmentation was better preserved with FLAIR-only ($88.47\%$) or T2-only ($86.09\%$) input than with T1-only input ($78.18\%$). These results indicate that segmentation performance depends on both the observed acquisition state and the tumour region being
predicted.

Detailed evaluation of overlap, sensitivity and boundary localisation further characterised performance across acquisition states (Tables~\ref{tab:unetr_brats2015_master},~\ref{tab:unetr_brats2018_master} and~\ref{tab:unetr_brats2020_master}). On BraTS 2020, the 95th-percentile Hausdorff distance (HD95) was $6.40\pm1.87$\,mm for WT and $8.37\pm2.88$\,mm for TC (across-state mean $\pm\,\mathrm{SD}_{\mathrm{state}}$; $n_{\mathrm{state}}=15$). ET showed the largest variation across acquisition states, with HD95 values of $6.82$\,mm for T1ce-only input and $18.47$\,mm, $21.24$\,mm and $19.83$\,mm for FLAIR-only, T1-only and T2-only inputs, respectively. The corresponding three-region sensitivity was $81.40\pm7.94\%$ (across-state mean $\pm\,\mathrm{SD}_{\mathrm{state}}$; $n_{\mathrm{state}}=15$).

\begin{figure*}[htbp]
    \centering
    \includegraphics[width=1.0\textwidth]{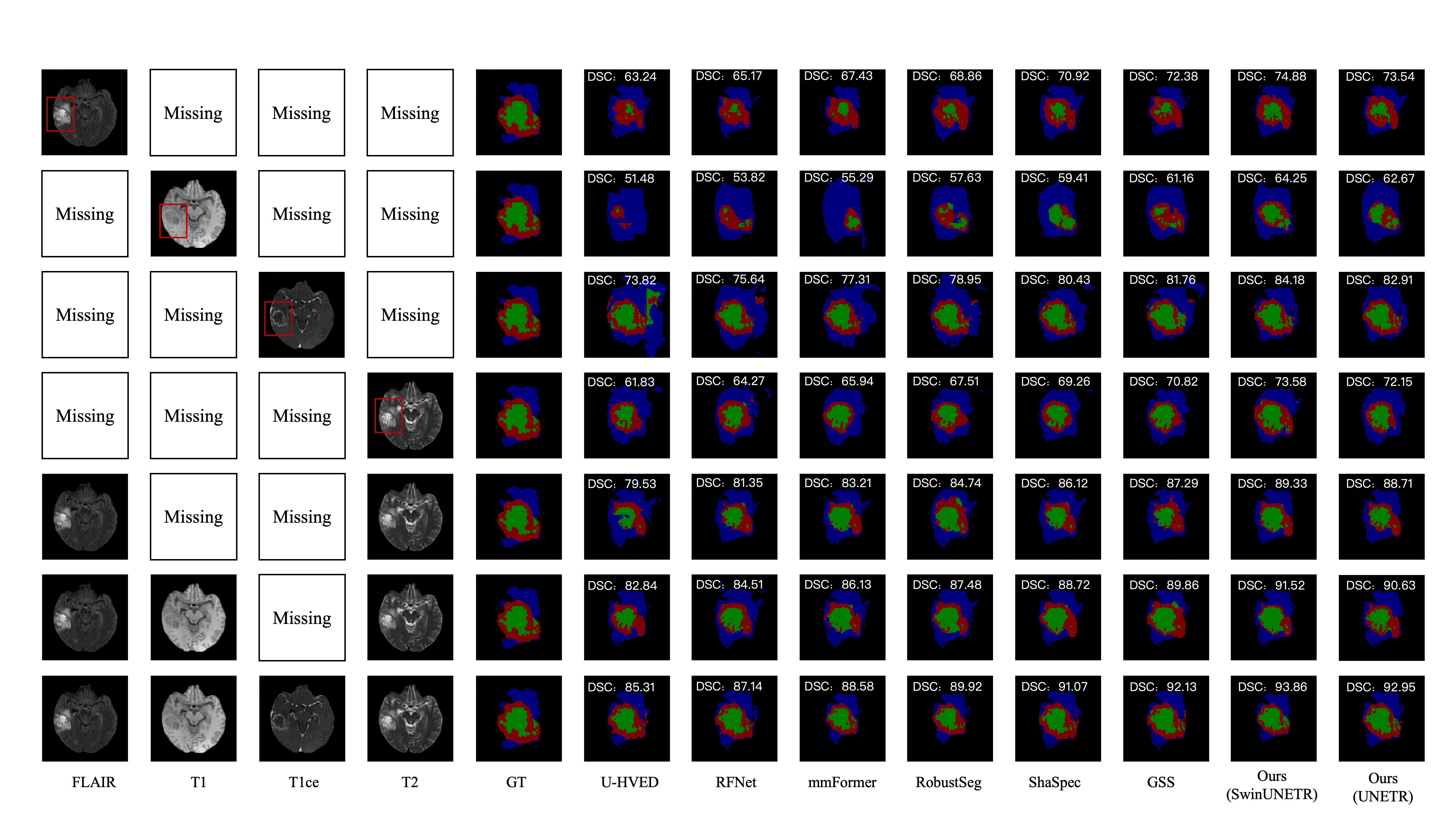} 
    \caption{\textbf{Qualitative segmentation results on BraTS 2020 under missing-sequence conditions.}
    Representative axial slices compare the reference masks with predictions from the evaluated methods under the acquisition states indicated in the figure. Peritumoural oedema (ED), enhancing tumour (ET), and necrotic and non-enhancing tumour core (NCR/NET) are shown in blue, red and green, respectively. The examples illustrate differences in the detection of small ET components, tumour-boundary continuity, false-positive regions and mask fragmentation.}
\label{fig:visual_comparison}
\end{figure*}

Qualitative inspection of BraTS 2020 slices under missing-sequence conditions further illustrated these state-dependent patterns (Fig.~\ref{fig:visual_comparison}). In the displayed examples, boundary fragmentation became more apparent as sequence availability decreased, particularly for smaller ET and NCR/NET components. These observations were consistent with the state-resolved Dice and HD95 measurements but were not quantified across cases.

\begin{table*}[t]
\centering

\caption{\textbf{Dice comparison across all 15 acquisition states on BraTS 2020.} 
Each column corresponds to one acquisition state, and Dice scores are reported as percentages. Filled and open circles denote available and missing MRI sequences, respectively. The sequence rows and acquisition-state indicators are ordered as FLAIR, T1ce, T1 and T2. M denotes the MRI-sequence availability mask. WT, TC and ET refer to whole tumour, tumour core and enhancing tumour, respectively; AVG is the arithmetic mean over the 15 states. The highest and second-highest distinct values in each column are shown in bold and underlined text, respectively; tied values share the same formatting. Gray highlighting identifies the two DeDP-KD backbone configurations.}

\label{tab:brats2020_main}
\renewcommand{\arraystretch}{1.05}
\setlength{\tabcolsep}{1.2mm}
\resizebox{\textwidth}{!}{
\begin{tabular}{c | l | cccc|c ccccc| cccc|c | c}
\toprule
\multirow{4}{*}{M}
& FLAIR & $\bullet$ & $\circ$ & $\circ$ & $\circ$ & $\bullet$ & $\bullet$ & $\bullet$ & $\circ$ & $\circ$ & $\circ$ & $\bullet$ & $\bullet$ & $\bullet$ & $\circ$ & $\bullet$ & \multirow{4}{*}{AVG} \\
& T1ce  & $\circ$ & $\bullet$ & $\circ$ & $\circ$ & $\bullet$ & $\circ$ & $\circ$ & $\bullet$ & $\bullet$ & $\circ$ & $\bullet$ & $\bullet$ & $\circ$ & $\bullet$ & $\bullet$ & \\
& T1    & $\circ$ & $\circ$ & $\bullet$ & $\circ$ & $\circ$ & $\bullet$ & $\circ$ & $\bullet$ & $\circ$ & $\bullet$ & $\bullet$ & $\circ$ & $\bullet$ & $\bullet$ & $\bullet$ & \\
& T2    & $\circ$ & $\circ$ & $\circ$ & $\bullet$ & $\circ$ & $\circ$ & $\bullet$ & $\circ$ & $\bullet$ & $\bullet$ & $\circ$ & $\bullet$ & $\bullet$ & $\bullet$ & $\bullet$ & \\
\midrule
\multirow{14}{*}{WT}
& HeMIS \citep{havaei2016hemis}                 & 52.29 & 64.58 & 63.01 & 79.85 & 69.37 & 65.29 & 81.56 & 72.50 & 84.45 & 82.31 & 73.31 & 84.64 & 83.03 & 85.19 & 85.19 & 75.10 \\
& U-HVED \citep{dorent2019hetero}               & 82.69 & 68.54 & 54.93 & 80.75 & 86.13 & 85.01 & 87.40 & 71.58 & 83.37 & 81.58 & 87.10 & 88.33 & 88.07 & 84.27 & 88.81 & 81.24 \\
& RobustSeg \citep{chen2019robust}              & 82.87 & 71.39 & 71.41 & 82.20 & 87.33 & 88.10 & 88.09 & 76.84 & 85.97 & 85.53 & 88.87 & 88.68 & 89.24 & 86.63 & 89.47 & 84.17 \\
& RFNet \citep{ding2021rfnet}                   & 86.42 & 77.34 & 76.46 & 86.21 & 89.55 & 89.30 & 89.35 & 81.00 & 87.45 & 87.95 & 90.39 & 90.20 & 90.42 & 88.59 & 90.77 & 86.76 \\
& UNet-MFI \citep{zhao2022mafi}                 & 82.27 & 73.18 & 72.10 & 82.45 & 83.64 & 84.34 & 84.85 & 77.30 & 83.44 & 83.52 & 85.45 & 85.70 & 85.85 & 84.20 & 84.93 & 82.21 \\
& mmFormer \citep{zhang2022mmformer}            & 87.40 & 78.47 & 77.97 & 86.14 & 89.34 & 89.79 & 89.85 & 81.75 & 87.81 & 87.81 & 90.11 & 90.38 & 90.57 & 88.16 & 90.64 & 87.08 \\
& MMANet \citep{wei2023mmanet}                  & 83.21 & 64.46 & 64.35 & 82.88 & 86.74 & 87.64 & 87.47 & 70.98 & 85.64 & 85.33 & 87.92 & 89.37 & 87.97 & 86.38 & 89.25 & 82.64 \\
& ShaSpec \citep{wang2023multi}                 & 84.10 & 70.36 & 70.23 & 83.95 & 88.65 & 89.07 & 88.70 & 76.02 & 86.21 & 87.15 & 89.47 & 89.43 & 90.07 & 87.62 & 90.11 & 84.74 \\
& M3AE \citep{liu2023m3ae}                      & 86.53 & 73.85 & 76.71 & 86.09 & 89.48 & 89.38 & 89.25 & 78.11 & 87.37 & 87.20 & 89.99 & 90.18 & 90.42 & 88.61 & 90.56 & 86.25 \\
& GSS \citep{qiu2023gss}                        & 86.36 & 72.45 & 73.33 & \underline{86.76} & 89.51 & \textbf{90.65} & 90.91 & 78.38 & 88.87 & \textbf{90.05} & 91.14 & \textbf{93.25} & 90.67 & 89.43 & \textbf{93.28} & 87.00 \\
& MAVP \citep{qiu2023modal}                     & 86.92 & \textbf{79.46} & \textbf{79.52} & 86.67 & 89.95 & 89.80 & 90.05 & \underline{83.10} & 88.35 & 87.93 & 90.61 & 90.84 & 90.63 & 88.87 & 91.03 & \underline{87.58} \\
& LS3M \citep{zhang2025incomplete}              & \textbf{88.66} & 78.24 & \underline{79.32} & \textbf{87.29} & \textbf{91.00} & \underline{90.57} & \textbf{91.45} & 82.58 & \textbf{89.18} & \underline{88.88} & \underline{91.52} & 91.87 & \underline{91.45} & \underline{89.75} & 92.15 & \textbf{88.26} \\
\rowcolor{gray!15}
& Ours (UNETR \citep{hatamizadeh2022unetr})     & 86.94 & 77.63 & 76.48 & 84.77 & 89.14 & 88.46 & 89.31 & 81.57 & 86.93 & 85.79 & 90.13 & 90.62 & 90.24 & 88.83 & 91.07 & 86.53 \\
\rowcolor{gray!15}
& Ours (Swin UNETR \citep{hatamizadeh2021swin}) & \underline{88.47} & \underline{79.26} & 78.18 & 86.09 & \underline{90.68} & 90.27 & \underline{91.08} & \textbf{83.46} & \underline{88.96} & 88.31 & \textbf{91.79} & \underline{92.28} & \textbf{91.87} & \textbf{90.48} & \underline{92.67} & \textbf{88.26} \\
\midrule
\multirow{14}{*}{TC}
& HeMIS \citep{havaei2016hemis}                 & 24.97 & 69.41 & 42.42 & 54.22 & 70.86 & 41.58 & 55.89 & 75.59 & 77.60 & 56.38 & 75.07 & 77.69 & 57.40 & 79.05 & 78.58 & 62.45 \\
& U-HVED \citep{dorent2019hetero}               & 51.15 & 73.01 & 36.73 & 57.43 & 76.86 & 55.10 & 61.87 & 76.49 & 77.85 & 59.39 & 79.51 & 78.68 & 63.46 & 79.99 & 80.40 & 67.19 \\
& RobustSeg \citep{chen2019robust}              & 60.72 & 76.68 & 54.30 & 61.88 & 81.85 & 68.18 & 68.20 & 80.28 & 82.44 & 66.46 & 82.76 & 81.89 & 70.46 & 82.85 & 82.87 & 73.45 \\
& RFNet \citep{ding2021rfnet}                   & 65.04 & 82.37 & 64.31 & 68.47 & 84.69 & 71.45 & 72.62 & 83.15 & 84.06 & 72.11 & 84.71 & 84.70 & 74.28 & 84.11 & 84.74 & 77.39 \\
& UNet-MFI \citep{zhao2022mafi}                 & 63.94 & 77.63 & 59.38 & 68.05 & 79.92 & 68.23 & 70.72 & 77.61 & 80.09 & 70.21 & 80.03 & 80.94 & 71.40 & 80.75 & 81.28 & 74.01 \\
& mmFormer \citep{zhang2022mmformer}            & 68.79 & 83.99 & 65.92 & 70.86 & 84.78 & 73.84 & 74.61 & 83.56 & 84.75 & 73.41 & 85.22 & 85.32 & 75.58 & 84.17 & 84.61 & 78.63 \\
& MMANet \citep{wei2023mmanet}                  & 65.79 & 74.05 & 57.47 & 70.21 & 85.21 & 72.73 & 72.65 & 80.99 & 85.24 & 71.88 & 85.87 & 85.68 & 74.48 & 86.39 & 86.63 & 77.02 \\
& ShaSpec \citep{wang2023multi}                 & 66.06 & 77.34 & 59.57 & 68.29 & 85.02 & 72.87 & 72.95 & 80.84 & 84.46 & 72.28 & 85.83 & 85.57 & 74.74 & 85.47 & 86.50 & 77.19 \\
& M3AE \citep{liu2023m3ae}                      & 68.04 & 81.39 & 66.00 & 70.27 & 82.01 & 73.82 & 74.95 & 82.39 & 83.01 & 72.54 & 82.44 & 83.06 & 75.09 & 84.06 & 84.40 & 77.56 \\
& GSS \citep{qiu2023gss}                        & 67.33 & 78.43 & 61.67 & 70.10 & 84.88 & 73.45 & 74.17 & 82.20 & 86.12 & 74.18 & 86.50 & \underline{88.39} & 74.33 & 86.28 & \underline{88.67} & 78.45 \\
& MAVP \citep{qiu2023modal}                     & 69.92 & \underline{84.26} & \underline{67.65} & 70.97 & \underline{86.59} & 74.44 & 74.48 & \underline{85.83} & \underline{86.29} & 72.88 & \underline{86.74} & 86.41 & 75.81 & 86.47 & 86.40 & 79.68 \\
& LS3M \citep{zhang2025incomplete}              & \textbf{71.98} & 83.61 & 66.67 & \textbf{72.30} & 86.32 & \underline{75.25} & \textbf{76.87} & 84.09 & 85.18 & \underline{74.32} & 86.05 & 85.84 & 76.87 & 85.83 & 85.86 & \underline{79.80} \\
\rowcolor{gray!15}
& Ours (UNETR \citep{hatamizadeh2022unetr})     & 69.54 & 82.73 & 66.47 & 70.36 & 85.17 & 73.08 & 74.06 & 85.04 & 85.63 & 72.18 & 86.34 & 86.87 & \underline{76.96} & \underline{87.03} & 87.58 & 79.27 \\
\rowcolor{gray!15}
& Ours (Swin UNETR \citep{hatamizadeh2021swin}) & \underline{71.87} & \textbf{84.86} & \textbf{68.97} & \underline{72.19} & \textbf{87.08} & \textbf{75.39} & \underline{76.28} & \textbf{86.97} & \textbf{87.49} & \textbf{74.78} & \textbf{88.26} & \textbf{88.79} & \textbf{79.18} & \textbf{88.97} & \textbf{89.38} & \textbf{81.36} \\
\midrule
\multirow{14}{*}{ET}
& HeMIS \citep{havaei2016hemis}                 & 9.00  & 63.24 & 16.53 & 28.70 & 68.31 & 13.99 & 20.91 & 70.71 & 70.30 & 28.58 & 70.80 & 71.36 & 29.53 & 71.67 & 71.49 & 47.01 \\
& U-HVED \citep{dorent2019hetero}               & 20.87 & 66.59 & 12.33 & 31.43 & 69.53 & 22.53 & 30.48 & 67.82 & 68.74 & 28.73 & 71.32 & 69.84 & 30.60 & 69.74 & 70.50 & 48.74 \\
& RobustSeg \citep{chen2019robust}              & 34.68 & 67.91 & 28.99 & 36.46 & 70.78 & 39.67 & 42.19 & 70.11 & 71.42 & 39.92 & 71.77 & 71.17 & 43.90 & 71.87 & 71.52 & 55.49 \\
& RFNet \citep{ding2021rfnet}                   & 40.47 & 74.27 & 37.51 & 43.59 & 76.45 & 43.81 & 46.99 & 75.22 & 73.94 & 46.37 & 77.01 & 76.38 & 48.95 & 76.38 & 76.64 & 60.93 \\
& UNet-MFI \citep{zhao2022mafi}                 & 39.70 & 69.42 & 29.38 & 46.00 & 70.13 & 40.06 & 48.69 & 69.25 & 72.32 & 45.71 & 71.28 & 70.88 & 46.55 & 72.00 & 71.41 & 57.52 \\
& mmFormer \citep{zhang2022mmformer}            & 42.37 & 80.08 & 38.03 & \underline{46.34} & 81.89 & 45.92 & 48.64 & 80.07 & 79.39 & 46.76 & 82.09 & 78.73 & 50.29 & 79.29 & 79.92 & 63.99 \\
& MMANet \citep{wei2023mmanet}                  & 36.40 & 66.07 & 28.22 & 41.91 & 70.43 & 41.50 & 44.23 & 68.87 & 71.86 & 43.58 & 71.94 & 71.98 & 44.60 & 71.81 & 72.43 & 56.39 \\
& ShaSpec \citep{wang2023multi}                 & 38.92 & 66.93 & 31.75 & 42.58 & 70.85 & 43.22 & 45.62 & 69.92 & 71.04 & 44.21 & 72.08 & 71.09 & 46.22 & 71.81 & 72.02 & 57.22 \\
& M3AE \citep{liu2023m3ae}                      & 40.49 & 72.43 & \textbf{39.93} & 45.97 & 74.66 & 43.20 & 47.30 & 75.42 & 76.81 & 46.63 & 75.94 & 77.08 & 48.19 & 77.40 & 78.00 & 61.30 \\
& GSS \citep{qiu2023gss}                        & 42.03 & 69.46 & 35.30 & 45.60 & 74.20 & \underline{47.78} & 49.33 & 74.41 & 74.78 & \underline{48.94} & 76.12 & 76.32 & 50.02 & 76.98 & 75.95 & 61.15 \\
& MAVP \citep{qiu2023modal}                     & 42.82 & \underline{81.36} & \underline{39.07} & \textbf{47.22} & 81.22 & 46.76 & 49.48 & \underline{81.72} & 80.13 & 47.28 & 81.83 & 80.01 & 51.05 & 82.06 & 80.98 & 64.87 \\
& LS3M \citep{zhang2025incomplete}              & 40.34 & 77.68 & 36.57 & 45.30 & 79.17 & 45.07 & \underline{51.53} & 79.49 & 78.69 & 47.04 & 80.75 & 80.51 & 51.53 & 81.53 & 80.94 & 63.74 \\
\rowcolor{gray!15}
& Ours (UNETR \citep{hatamizadeh2022unetr})     & \underline{43.86} & 80.74 & 35.97 & 39.87 & \underline{82.06} & 47.18 & 49.57 & 81.46 & \underline{82.17} & 46.28 & \underline{83.27} & \underline{83.09} & \underline{53.46} & \underline{83.86} & \underline{84.29} & \underline{65.14} \\
\rowcolor{gray!15}
& Ours (Swin UNETR \citep{hatamizadeh2021swin}) & \textbf{46.08} & \textbf{83.59} & 38.58 & 42.09 & \textbf{84.87} & \textbf{50.31} & \textbf{52.37} & \textbf{84.29} & \textbf{84.68} & \textbf{49.08} & \textbf{85.49} & \textbf{85.12} & \textbf{56.39} & \textbf{85.93} & \textbf{86.31} & \textbf{67.68} \\
\bottomrule
\end{tabular}
}
\end{table*}

\begin{table*}[htbp]
\centering

\caption{\textbf{DeDP-KD performance with UNETR across all fifteen acquisition states on BraTS 2015.}  
Each acquisition-state column reports the mean across the 55 BraTS 2015 test cases. Filled and open circles indicate available and unavailable MRI sequences, respectively. Sequence rows and acquisition-state indicators are ordered as FLAIR, T1ce, T1 and T2. WT, TC and ET denote whole tumour, tumour core and enhancing tumour, respectively. The Mean row is the arithmetic mean of WT, TC and ET within each acquisition state. The final column reports the unweighted mean (AVG) and sample standard deviation, $\mathrm{SD}_{\mathrm{state}}$, of the fifteen state-level means ($n_{\mathrm{state}}=15$); $\mathrm{SD}_{\mathrm{state}}$ describes variation across acquisition states rather than between-case variation or uncertainty in the mean. Dice and sensitivity (SEN) are reported as percentages, and HD95 denotes the 95th-percentile Hausdorff distance in millimetres. All summary statistics were calculated from unrounded values and rounded only for display. Upward and downward arrows indicate preferred higher and lower values, respectively.}

\label{tab:unetr_brats2015_master}
\renewcommand{\arraystretch}{1.50}
\setlength{\tabcolsep}{1.0mm}
\resizebox{\textwidth}{!}{
\begin{tabular}{c | l | cccc | cccccc | cccc | c | c} 
\toprule
\multirow{4}{*}{\textbf{Metric}} 
& FLAIR & $\bullet$ & $\circ$ & $\circ$ & $\circ$ & $\bullet$ & $\bullet$ & $\bullet$ & $\circ$ & $\circ$ & $\circ$ & $\bullet$ & $\bullet$ & $\bullet$ & $\circ$ & $\bullet$ & \multirow{4}{*}{\shortstack{\textbf{AVG}\\($\pm\,\mathrm{SD}_{\mathrm{state}}$)}} \\
& T1ce  & $\circ$ & $\bullet$ & $\circ$ & $\circ$ & $\bullet$ & $\circ$ & $\circ$ & $\bullet$ & $\bullet$ & $\circ$ & $\bullet$ & $\bullet$ & $\circ$ & $\bullet$ & $\bullet$ & \\
& T1    & $\circ$ & $\circ$ & $\bullet$ & $\circ$ & $\circ$ & $\bullet$ & $\circ$ & $\bullet$ & $\circ$ & $\bullet$ & $\bullet$ & $\circ$ & $\bullet$ & $\bullet$ & $\bullet$ & \\
& T2    & $\circ$ & $\circ$ & $\circ$ & $\bullet$ & $\circ$ & $\circ$ & $\bullet$ & $\circ$ & $\bullet$ & $\bullet$ & $\circ$ & $\bullet$ & $\bullet$ & $\bullet$ & $\bullet$ & \\
\midrule

\multirow{4}{*}{\rotatebox{90}{\textbf{Dice (\%) $\uparrow$}}}
& WT   & 88.38 & 78.79 & 75.36 & 85.70 & 89.95 & 88.88 & 90.15 & 82.96 & 87.40 & 86.04 & 90.45 & 90.67 & 90.29 & 87.93 & 90.85 & 86.92$\pm$4.61 \\
& TC   & 58.32 & 78.45 & 52.29 & 57.64 & 82.79 & 63.43 & 64.77 & 80.98 & 82.30 & 61.12 & 84.31 & 85.14 & 65.52 & 82.39 & 85.95 & 72.36$\pm$12.06 \\
& ET   & 38.39 & 78.31 & 34.36 & 36.70 & 81.76 & 41.59 & 43.84 & 79.97 & 81.06 & 40.04 & 83.42 & 83.98 & 47.49 & 82.17 & 84.12 & 62.48$\pm$21.68 \\
\cmidrule{2-18}
& \textbf{Mean} & 61.70 & 78.52 & 54.00 & 60.01 & 84.83 & 64.63 & 66.25 & 81.30 & 83.59 & 62.40 & 86.06 & 86.60 & 67.77 & 84.16 & 86.97 & 73.92$\pm$11.73 \\

\midrule

\multirow{4}{*}{\rotatebox{90}{\textbf{HD95 (mm) $\downarrow$}}}
& WT   & 10.65 & 15.92 & 19.25 & 12.18 & 6.62  & 9.55  & 8.92  & 14.62 & 12.95 & 11.22 & 6.12  & 5.75  & 7.82  & 11.15 & 4.48  & 10.48$\pm$4.11 \\
& TC   & 15.82 & 10.12 & 19.95 & 16.22 & 7.35  & 14.92 & 14.25 & 9.22  & 8.95  & 15.22 & 6.82  & 6.22  & 12.85 & 8.22  & 5.64  & 11.44$\pm$4.42 \\
& ET   & 18.95 & 7.12  & 21.82 & 19.25 & 6.12  & 17.82 & 17.15 & 6.82  & 6.62  & 18.25 & 5.48  & 5.22  & 15.82 & 6.12  & 3.85  & 11.76$\pm$6.62 \\
\cmidrule{2-18}
& \textbf{Mean} & 15.14 & 11.05 & 20.34 & 15.88 & 6.70  & 14.10 & 13.44 & 10.22 & 9.51  & 14.90 & 6.14  & 5.73  & 12.16 & 8.50  & 4.66  & 11.23$\pm$4.46 \\

\midrule

\multirow{4}{*}{\rotatebox{90}{\textbf{SEN (\%) $\uparrow$}}}
& WT   & 81.45 & 70.18 & 66.75 & 78.85 & 88.48 & 83.18 & 84.55 & 72.28 & 80.75 & 80.18 & 89.55 & 90.48 & 86.15 & 82.28 & 92.80 & 81.86$\pm$7.53 \\
& TC   & 72.38 & 81.35 & 63.68 & 70.35 & 84.75 & 73.68 & 75.35 & 82.48 & 83.38 & 71.35 & 86.68 & 87.75 & 76.68 & 84.48 & 89.60 & 78.93$\pm$7.59 \\
& ET   & 66.62 & 83.75 & 58.92 & 64.22 & 86.62 & 68.22 & 69.75 & 84.02 & 84.75 & 65.62 & 88.22 & 88.95 & 71.22 & 86.02 & 90.78 & 77.18$\pm$10.95 \\
\cmidrule{2-18}
& \textbf{Mean} & 73.48 & 78.43 & 63.12 & 71.14 & 86.62 & 75.03 & 76.55 & 79.59 & 82.96 & 72.38 & 88.15 & 89.06 & 78.02 & 84.26 & 91.06 & 79.32$\pm$7.75 \\

\bottomrule
\end{tabular}
}
\end{table*}
\begin{table*}[htbp]
\centering

\caption{\textbf{DeDP-KD performance with UNETR across all fifteen acquisition states on BraTS 2018.}  
Each acquisition-state column reports the mean across the 57 BraTS 2018 test cases. Filled and open circles indicate available and unavailable MRI sequences, respectively. Sequence rows and acquisition-state indicators are ordered as FLAIR, T1ce, T1 and T2. WT, TC and ET denote whole tumour, tumour core and enhancing tumour, respectively. The Mean row is the arithmetic mean of WT, TC and ET within each acquisition state. The final column reports the unweighted mean (AVG) and sample standard deviation, $\mathrm{SD}_{\mathrm{state}}$, of the fifteen state-level means ($n_{\mathrm{state}}=15$); $\mathrm{SD}_{\mathrm{state}}$ describes variation across acquisition states rather than between-case variation or uncertainty in the mean. Dice and sensitivity (SEN) are reported as percentages, and HD95 denotes the 95th-percentile Hausdorff distance in millimetres. All summary statistics were calculated from unrounded values and rounded only for display. Upward and downward arrows indicate preferred higher and lower values, respectively.}

\label{tab:unetr_brats2018_master}
\renewcommand{\arraystretch}{1.50}
\setlength{\tabcolsep}{1.0mm}
\resizebox{\textwidth}{!}{
\begin{tabular}{c | l | cccc | cccccc | cccc | c | c} 
\toprule
\multirow{4}{*}{\textbf{Metric}} 
& FLAIR & $\bullet$ & $\circ$ & $\circ$ & $\circ$ & $\bullet$ & $\bullet$ & $\bullet$ & $\circ$ & $\circ$ & $\circ$ & $\bullet$ & $\bullet$ & $\bullet$ & $\circ$ & $\bullet$ & \multirow{4}{*}{\shortstack{\textbf{AVG}\\($\pm\,\mathrm{SD}_{\mathrm{state}}$)}} \\
& T1ce  & $\circ$ & $\bullet$ & $\circ$ & $\circ$ & $\bullet$ & $\circ$ & $\circ$ & $\bullet$ & $\bullet$ & $\circ$ & $\bullet$ & $\bullet$ & $\circ$ & $\bullet$ & $\bullet$ & \\
& T1    & $\circ$ & $\circ$ & $\bullet$ & $\circ$ & $\circ$ & $\bullet$ & $\circ$ & $\bullet$ & $\circ$ & $\bullet$ & $\bullet$ & $\circ$ & $\bullet$ & $\bullet$ & $\bullet$ & \\
& T2    & $\circ$ & $\circ$ & $\circ$ & $\bullet$ & $\circ$ & $\circ$ & $\bullet$ & $\circ$ & $\bullet$ & $\bullet$ & $\circ$ & $\bullet$ & $\bullet$ & $\bullet$ & $\bullet$ & \\
\midrule

\multirow{4}{*}{\rotatebox{90}{\textbf{Dice (\%) $\uparrow$}}}
& WT   & 88.42 & 78.69 & 75.54 & 86.11 & 90.07 & 88.93 & 90.18 & 82.89 & 87.28 & 86.17 & 90.64 & 90.81 & 90.49 & 88.06 & 90.82 & 87.02$\pm$4.62 \\
& TC   & 63.61 & 81.16 & 58.03 & 62.90 & 85.91 & 69.19 & 70.48 & 84.04 & 85.13 & 66.85 & 86.83 & 86.90 & 72.51 & 85.81 & 87.05 & 76.44$\pm$10.51 \\
& ET   & 37.18 & 75.51 & 32.64 & 35.39 & 80.07 & 40.19 & 42.28 & 77.63 & 78.86 & 38.61 & 81.67 & 82.93 & 46.09 & 80.15 & 83.85 & 60.87$\pm$21.57 \\
\cmidrule{2-18}
& \textbf{Mean} & 63.07 & 78.45 & 55.40 & 61.47 & 85.35 & 66.10 & 67.65 & 81.52 & 83.76 & 63.88 & 86.38 & 86.88 & 69.70 & 84.67 & 87.24 & 74.78$\pm$11.17 \\

\midrule

\multirow{4}{*}{\rotatebox{90}{\textbf{HD95 (mm) $\downarrow$}}}
& WT   & 9.63  & 15.48 & 18.76 & 11.82 & 6.78  & 9.12  & 8.46  & 14.15 & 12.63 & 10.87 & 6.14  & 5.68  & 7.89  & 11.45 & 4.89  & 10.25$\pm$3.92 \\
& TC   & 14.88 & 10.23 & 18.96 & 15.62 & 7.48  & 13.97 & 13.31 & 9.48  & 9.24  & 14.46 & 6.82  & 6.38  & 12.18 & 8.52  & 5.57  & 11.14$\pm$3.98 \\
& ET   & 18.24 & 7.18  & 20.83 & 18.47 & 6.12  & 16.89 & 16.21 & 6.83  & 6.68  & 17.58 & 5.62  & 5.38  & 14.87 & 6.32  & 4.53  & 11.45$\pm$6.10 \\
\cmidrule{2-18}
& \textbf{Mean} & 14.25 & 10.96 & 19.52 & 15.30 & 6.79  & 13.33 & 12.66 & 10.15 & 9.52  & 14.30 & 6.19  & 5.81  & 11.65 & 8.76  & 4.99  & 10.95$\pm$4.08 \\

\midrule

\multirow{4}{*}{\rotatebox{90}{\textbf{SEN (\%) $\uparrow$}}}
& WT   & 85.24 & 78.12 & 74.53 & 82.38 & 90.62 & 87.84 & 89.17 & 81.46 & 85.22 & 84.13 & 92.48 & 93.12 & 91.04 & 86.79 & 93.41 & 86.37$\pm$5.60 \\
& TC   & 70.52 & 82.38 & 65.84 & 70.23 & 86.18 & 73.76 & 75.12 & 84.52 & 85.14 & 72.39 & 88.17 & 88.92 & 77.23 & 86.48 & 90.83 & 79.85$\pm$8.06 \\
& ET   & 46.82 & 80.48 & 42.13 & 45.18 & 83.76 & 51.24 & 53.48 & 82.12 & 82.97 & 49.83 & 85.12 & 85.88 & 57.62 & 84.18 & 89.79 & 68.04$\pm$18.41 \\
\cmidrule{2-18}
& \textbf{Mean} & 67.53 & 80.33 & 60.83 & 65.93 & 86.85 & 70.95 & 72.59 & 82.70 & 84.44 & 68.78 & 88.59 & 89.31 & 75.30 & 85.82 & 91.34 & 78.09$\pm$9.81 \\

\bottomrule
\end{tabular}
}
\end{table*}

\begin{table*}[htbp]
\centering
\caption{\textbf{DeDP-KD performance with UNETR across all fifteen acquisition states on BraTS 2020.}  
Each acquisition-state column reports the mean across the 74 BraTS 2020 test cases. Filled and open circles indicate available and unavailable MRI sequences, respectively. Sequence rows and acquisition-state indicators are ordered as FLAIR, T1ce, T1 and T2. WT, TC and ET denote whole tumour, tumour core and enhancing tumour, respectively. The Mean row is the arithmetic mean of WT, TC and ET within each acquisition state. The final column reports the unweighted mean (AVG) and sample standard deviation, $\mathrm{SD}_{\mathrm{state}}$, of the fifteen state-level means ($n_{\mathrm{state}}=15$); $\mathrm{SD}_{\mathrm{state}}$ describes variation across acquisition states rather than between-case variation or uncertainty in the mean. Dice and sensitivity (SEN) are reported as percentages, and HD95 denotes the 95th-percentile Hausdorff distance in millimetres. All summary statistics were calculated from unrounded values and rounded only for display. Upward and downward arrows indicate preferred higher and lower values, respectively.}

\label{tab:unetr_brats2020_master}
\renewcommand{\arraystretch}{1.50}
\setlength{\tabcolsep}{1.0mm}
\resizebox{\textwidth}{!}{
\begin{tabular}{c | l | cccc | cccccc | cccc | c | c} 
\toprule
\multirow{4}{*}{\textbf{Metric}} 
& FLAIR & $\bullet$ & $\circ$ & $\circ$ & $\circ$ & $\bullet$ & $\bullet$ & $\bullet$ & $\circ$ & $\circ$ & $\circ$ & $\bullet$ & $\bullet$ & $\bullet$ & $\circ$ & $\bullet$ & \multirow{4}{*}{\shortstack{\textbf{AVG}\\($\pm\,\mathrm{SD}_{\mathrm{state}}$)}} \\
& T1ce  & $\circ$ & $\bullet$ & $\circ$ & $\circ$ & $\bullet$ & $\circ$ & $\circ$ & $\bullet$ & $\bullet$ & $\circ$ & $\bullet$ & $\bullet$ & $\circ$ & $\bullet$ & $\bullet$ & \\
& T1    & $\circ$ & $\circ$ & $\bullet$ & $\circ$ & $\circ$ & $\bullet$ & $\circ$ & $\bullet$ & $\circ$ & $\bullet$ & $\bullet$ & $\circ$ & $\bullet$ & $\bullet$ & $\bullet$ & \\
& T2    & $\circ$ & $\circ$ & $\circ$ & $\bullet$ & $\circ$ & $\circ$ & $\bullet$ & $\circ$ & $\bullet$ & $\bullet$ & $\circ$ & $\bullet$ & $\bullet$ & $\bullet$ & $\bullet$ & \\
\midrule

\multirow{4}{*}{\rotatebox{90}{\textbf{Dice (\%) $\uparrow$}}}
& WT   & 86.94 & 77.63 & 76.48 & 84.77 & 89.14 & 88.46 & 89.31 & 81.57 & 86.93 & 85.79 & 90.13 & 90.62 & 90.24 & 88.83 & 91.07 & 86.53$\pm$4.60 \\
& TC   & 69.54 & 82.73 & 66.47 & 70.36 & 85.17 & 73.08 & 74.06 & 85.04 & 85.63 & 72.18 & 86.34 & 86.87 & 76.96 & 87.03 & 87.58 & 79.27$\pm$7.64 \\
& ET   & 43.86 & 80.74 & 35.97 & 39.87 & 82.06 & 47.18 & 49.57 & 81.46 & 82.17 & 46.28 & 83.27 & 83.09 & 53.46 & 83.86 & 84.29 & 65.14$\pm$19.74 \\
\cmidrule{2-18}
& \textbf{Mean} & 66.78 & 80.37 & 59.64 & 65.00 & 85.46 & 69.57 & 70.98 & 82.69 & 84.91 & 68.08 & 86.58 & 86.86 & 73.55 & 86.57 & 87.65 & 76.98$\pm$9.65 \\

\midrule

\multirow{4}{*}{\rotatebox{90}{\textbf{HD95 (mm) $\downarrow$}}}
& WT   & 6.24  & 9.83  & 10.47 & 7.12  & 5.38  & 5.82  & 5.31  & 8.43  & 6.17  & 6.84  & 4.88  & 4.73  & 4.81  & 5.52  & 4.52  & 6.40$\pm$1.87 \\
& TC   & 11.83 & 7.24  & 13.48 & 11.52 & 6.13  & 10.78 & 10.22 & 6.18  & 6.02  & 11.14 & 5.72  & 5.48  & 9.17  & 5.42  & 5.23  & 8.37$\pm$2.88 \\
& ET   & 18.47 & 6.82  & 21.24 & 19.83 & 6.32  & 16.84 & 15.91 & 6.53  & 6.18  & 17.12 & 5.83  & 5.92  & 14.18 & 5.61  & 4.34  & 11.41$\pm$6.27 \\
\cmidrule{2-18}
& \textbf{Mean} & 12.18 & 7.96  & 15.06 & 12.82 & 5.94  & 11.15 & 10.48 & 7.05  & 6.12  & 11.70 & 5.48  & 5.38  & 9.39  & 5.52  & 4.70  & 8.73$\pm$3.31 \\

\midrule

\multirow{4}{*}{\rotatebox{90}{\textbf{SEN (\%) $\uparrow$}}}
& WT   & 88.52 & 83.24 & 82.13 & 87.78 & 91.23 & 90.62 & 90.97 & 86.42 & 89.14 & 88.48 & 92.12 & 92.53 & 91.78 & 90.68 & 92.83 & 89.23$\pm$3.24 \\
& TC   & 76.24 & 86.13 & 74.82 & 77.21 & 88.47 & 78.93 & 79.62 & 87.82 & 88.23 & 78.14 & 89.21 & 89.68 & 82.48 & 89.58 & 90.82 & 83.83$\pm$5.77 \\
& ET   & 52.13 & 84.18 & 46.52 & 48.87 & 85.83 & 56.22 & 58.14 & 84.88 & 85.37 & 55.63 & 86.48 & 86.23 & 62.42 & 86.87 & 87.42 & 71.15$\pm$16.74 \\
\cmidrule{2-18}
& \textbf{Mean} & 72.30 & 84.52 & 67.82 & 71.29 & 88.51 & 75.26 & 76.24 & 86.37 & 87.58 & 74.08 & 89.27 & 89.48 & 78.89 & 89.04 & 90.36 & 81.40$\pm$7.94 \\

\bottomrule
\end{tabular}
}
\end{table*}

\subsection{Performance patterns across BraTS editions}
\label{subsec:cross_edition_results}

We next examined performance across the three BraTS benchmark editions (Table~\ref{tab:brats151820_main}). On BraTS 2020, Swin UNETR achieved state-averaged Dice scores of $88.26\%$, $81.36\%$ and $67.68\%$ for WT, TC and ET, respectively. On BraTS 2015, Swin UNETR achieved Dice scores of $87.48\%$, $73.21\%$ and $63.35\%$ for WT, TC and ET, with a mean of $74.68\%$. On BraTS 2018, the corresponding values were $87.76\%$, $77.31\%$ and $62.18\%$, with a mean of $75.75\%$.

Across benchmark editions, performance remained consistently high for WT, whereas ET remained the most challenging region to identify with the greatest variability. Swin UNETR maintained higher mean Dice than UNETR in all three editions, with differences of $2.12$ percentage points on BraTS 2020, $0.76$ percentage points on BraTS 2015 and $0.97$ percentage points on BraTS 2018. The relative performance rankings of tumour regions and backbone architectures were consistent across the three edition-specific test sets.

\begin{table*}[t]
\centering
\caption{\textbf{Mean Dice across fifteen acquisition states on BraTS 2015, BraTS 2018, and BraTS 2020.}  
Dice scores are reported as percentages and averaged over 14 missing-sequence states plus the complete state. WT, TC and ET denote whole tumour, tumour core and enhancing tumour, respectively. For DeDP-KD, the three-region mean was calculated as $(\mathrm{WT}+\mathrm{TC}+\mathrm{ET})/3$ using unrounded regional averages and rounded only for display. Baseline values were transcribed from the cited studies and are shown for descriptive context. Bold and underlined entries indicate the highest and second-highest displayed results, respectively. Grey shading identifies the two DeDP-KD configurations.}

\label{tab:brats151820_main}
\renewcommand{\arraystretch}{1.08}
\setlength{\tabcolsep}{3pt}
\resizebox{\textwidth}{!}{
\begin{tabular}{l cccc|cccc|cccc}
\toprule
\multirow{2}{*}{Methods} & \multicolumn{4}{c}{BraTS2015 Dice (\%)} & \multicolumn{4}{c}{BraTS2018 Dice (\%)} & \multicolumn{4}{c}{BraTS2020 Dice (\%)} \\
\cmidrule(lr){2-5}\cmidrule(lr){6-9}\cmidrule(lr){10-13}
& WT & TC & ET & Mean & WT & TC & ET & Mean & WT & TC & ET & Mean \\
\midrule
HeMIS \citep{havaei2016hemis}                & 68.22 & 54.07  & 43.86 & 55.39 & 78.60 & 59.70  & 48.10 & 62.13 & 75.10 & 62.45 & 47.01 & 61.52 \\
U-HVED \citep{dorent2019hetero}              & 81.57 & 64.68 & 56.76 & 67.67 & 80.10 & 64.00 & 50.00 & 64.70 & 81.24 & 67.19 & 48.74 & 65.72 \\
RobustSeg \citep{chen2019robust}             & 84.45 & 69.19 & 57.33 & 70.32 & 84.39 & 69.78 & 51.03 & 68.40 & 84.17 & 73.45 & 55.49 & 71.04 \\
mmFormer \citep{zhang2022mmformer}           & 85.67 & 69.96 & 61.77 & 72.47 & 86.38 & 75.82 & 59.12 & 73.77 & 87.08 & 78.63 & 63.99 & 76.57 \\
MAVP \citep{qiu2023modal}                    & 86.56 & 71.94 & 62.06 & 73.52 & 86.60 & 76.00 & 60.01 & 74.20 & \underline{87.58} & \underline{79.68} & 64.87 & \underline{77.38} \\
\rowcolor{gray!6}
Ours (UNETR \citep{hatamizadeh2022unetr})    & \underline{86.92} & \underline{72.36} & \underline{62.48} & \underline{73.92} & \underline{87.02} & \underline{76.44} & \underline{60.87} & \underline{74.78} & 86.53 & 79.27 & \underline{65.14} & 76.98 \\
\rowcolor{gray!6}
Ours (Swin UNETR \citep{hatamizadeh2021swin}) & \textbf{87.48} & \textbf{73.21} & \textbf{63.35} & \textbf{74.68} & \textbf{87.76} & \textbf{77.31} & \textbf{62.18} & \textbf{75.75} & \textbf{88.26} & \textbf{81.36} & \textbf{67.68} & \textbf{79.10}\\
\bottomrule
\end{tabular}
}
\end{table*}

\subsection{Complementary effects of model components}
\label{subsec:mechanism_results}

We evaluated the contribution of individual DeDP-KD components using UNETR on BraTS 2020 (Table~\ref{tab:ablation_components_multimetric}). The analysis included General Prompts (GP), Expert Prompts (EP), knowledge distillation (KD) and FiLM Region Adaptor Heads (RA). The frozen-encoder baseline with a trainable decoder achieved a three-region mean Dice of $69.52\%$. Each single-component configuration had a higher displayed mean Dice than the baseline: $70.23\%$ for GP, $70.86\%$ for RA, $71.44\%$ for KD and $72.92\%$ for EP. The largest displayed case-specific difference was observed for ET with EP, increasing from $51.86\%$ at baseline to $58.47\%$.

\begin{table*}[t]
\centering
\caption{\textbf{Component ablation of DeDP-KD with UNETR on BraTS 2020.} 
All configurations were evaluated under the fifteen acquisition states. Checkmarks and crosses indicate whether a component is included or omitted. $P_G$ and $P_E$ denote General Prompts and Expert Prompts; RA denotes FiLM Region Adaptor Heads; KD denotes knowledge distillation. WT, TC and ET denote whole tumour, tumour core and enhancing tumour, respectively. WT, TC and ET report means across 74 case-level Dice averages, each formed over the fifteen acquisition states. For each metric, one overall summary was formed per case by averaging over the fifteen acquisition states and WT, TC and ET. The table reports the mean $\pm\,\mathrm{SD}_{\mathrm{case}}$ of these overall case-level summaries across the 74 BraTS 2020 test cases, where $\mathrm{SD}_{\mathrm{case}}$ is the sample standard deviation across cases. Dice and sensitivity are reported as percentages, and HD95 is reported in millimetres. Boldface denotes the numerically best displayed value and does not indicate statistical significance; grey shading identifies the complete configuration. No hypothesis tests were performed.}
\label{tab:ablation_components_multimetric}
\renewcommand{\arraystretch}{1.15}
\setlength{\tabcolsep}{5pt}
\resizebox{\textwidth}{!}{
\begin{tabular}{c c c c | c c c c | c c}
\toprule
\multicolumn{4}{c|}{\textbf{Components}} & \multicolumn{4}{c|}{\textbf{Dice (\%) $\uparrow$}} & \textbf{HD95 (mm) $\downarrow$} & \textbf{Sensitivity (\%) $\uparrow$} \\
\cmidrule(lr){1-4} \cmidrule(lr){5-8} \cmidrule(lr){9-9} \cmidrule(lr){10-10}
$P_G$ & $P_E$ & RA & KD & WT & TC & ET
& \shortstack{Mean\\($\pm\,\mathrm{SD}_{\mathrm{case}}$)}
& \shortstack{Mean\\($\pm\,\mathrm{SD}_{\mathrm{case}}$)}
& \shortstack{Mean\\($\pm\,\mathrm{SD}_{\mathrm{case}}$)} \\
\midrule
\xmark & \xmark & \xmark & \xmark & 83.28 & 73.42 & 51.86 & 69.52 $\pm$ 4.85 & 17.83 $\pm$ 3.65 & 70.69 $\pm$ 5.12 \\
\cmark & \xmark & \xmark & \xmark & 83.86 & 73.95 & 52.88 & 70.23 $\pm$ 4.69 & 17.22 $\pm$ 3.52 & 71.53 $\pm$ 4.98 \\
\xmark & \cmark & \xmark & \xmark & 84.68 & 75.61 & 58.47 & 72.92 $\pm$ 4.10 & 14.77 $\pm$ 3.04 & 75.52 $\pm$ 4.44 \\
\xmark & \xmark & \cmark & \xmark & 83.79 & 74.08 & 54.71 & 70.86 $\pm$ 4.56 & 15.87 $\pm$ 3.41 & 74.13 $\pm$ 4.85 \\
\xmark & \xmark & \xmark & \cmark & 84.12 & 74.96 & 55.23 & 71.44 $\pm$ 4.43 & 14.49 $\pm$ 3.30 & 73.20 $\pm$ 4.74 \\
\xmark & \xmark & \cmark & \cmark & 84.56 & 75.63 & 57.89 & 72.69 $\pm$ 4.15 & 12.59 $\pm$ 3.08 & 76.56 $\pm$ 4.49 \\
\cmark & \cmark & \xmark & \xmark & 85.47 & 77.42 & 61.38 & 74.76 $\pm$ 3.70 & 13.18 $\pm$ 2.71 & 77.49 $\pm$ 4.07 \\
\cmark & \cmark & \xmark & \cmark & 86.21 & 78.93 & 63.27 & 76.14 $\pm$ 3.39 & 10.27 $\pm$ 2.46 & 79.47 $\pm$ 3.80 \\
\cmark & \cmark & \cmark & \xmark & 85.18 & 77.96 & 62.96 & 75.37 $\pm$ 3.56 & 11.82 $\pm$ 2.60 & 80.20 $\pm$ 3.95 \\
\xmark & \cmark & \cmark & \cmark & 85.96 & 78.81 & 64.42 & 76.40 $\pm$ 3.34 & 9.23 $\pm$ 2.41  & 80.85 $\pm$ 3.74 \\
\cmark & \xmark & \cmark & \cmark & 84.72 & 77.54 & 62.39 & 74.88 $\pm$ 3.67 & 10.71 $\pm$ 2.69 & 78.88 $\pm$ 4.05 \\
\rowcolor{gray!12}
\cmark & \cmark & \cmark & \cmark & \textbf{86.53} & \textbf{79.27} & \textbf{65.14} & \textbf{76.98 $\pm$ 3.21} & \textbf{8.73 $\pm$ 2.31} & \textbf{81.40 $\pm$ 3.63} \\
\bottomrule
\end{tabular}
}
\end{table*}
Combining GP and EP increased mean Dice to $74.76\%$. Adding KD to both prompts further increased mean Dice to $76.14\%$, whereas adding RA resulted in $75.37\%$. The configuration containing EP, RA and KD without GP achieved $76.40\%$, while GP, RA and KD without EP achieved $74.88\%$. The complete configuration containing GP, EP, RA and KD achieved Dice values of $86.53\%$, $79.27\%$ and $65.14\%$ for WT, TC and ET, respectively. Across the 74 case-level summaries, the complete configuration achieved an overall Dice of $76.98\pm3.21\%$, an overall HD95 of $8.73\pm2.31$\,mm and an overall sensitivity of $81.40\pm3.63\%$ (mean $\pm\,\mathrm{SD}_{\mathrm{case}}$). In the tested leave-one-component-out configurations, removing any component reduced mean Dice relative to the complete configuration.

We further examined sensitivity to prompt capacity, depth allocation and knowledge distillation settings (Tables~\ref{tab:ablation_prompt_length}, \ref{tab:ablation_stage_split} and \ref{tab:ablation_kd}). With the UNETR split fixed at $N_1=6$, increasing prompt length $L_p$ from 1 to 5 increased mean Dice from $75.63\%$ to $76.98\%$. Larger prompt lengths produced slightly lower values, with $L_p=10$ and $L_p=20$ achieving $76.71\%$ and $76.18\%$, respectively.
\begin{table*}[t]
\centering

\caption{\textbf{Prompt-length sensitivity analysis of DeDP-KD with UNETR on BraTS 2020.}  
Each setting was evaluated under the fifteen acquisition states, with the encoder-block split fixed at $N_1=6$. $L_p$ denotes the number of tokens per prompt. WT, TC and ET report means across 74 case-level Dice averages, each formed over the fifteen acquisition states. For each case, the three regional averages were then averaged with equal weight to obtain one overall Dice value. The final column reports the mean $\pm\,\mathrm{SD}_{\mathrm{case}}$ of these overall values across the 74 BraTS 2020 test cases, where $\mathrm{SD}_{\mathrm{case}}$ is the sample standard deviation across cases. Dice is reported as a percentage. Boldface and grey shading identify the selected default setting.}

\label{tab:ablation_prompt_length}
\renewcommand{\arraystretch}{1.10}
\setlength{\tabcolsep}{20pt}
\begin{tabular}{c c c c c}
\toprule
$L_{p}$ & WT & TC & ET
& \shortstack{Mean\\($\pm\,\mathrm{SD}_{\mathrm{case}}$)} \\
\midrule
1                         & 85.74 & 78.03 & 63.12 & 75.63$\pm$3.58 \\
\rowcolor{gray!12}
5 \textit{(default)}       & \textbf{86.53} & \textbf{79.27} & \textbf{65.14} & \textbf{76.98$\pm$3.21} \\
10                        & 86.34 & 79.01 & 64.78 & 76.71$\pm$3.32 \\
20                        & 85.98 & 78.62 & 63.95 & 76.18$\pm$3.45 \\
\bottomrule
\end{tabular}
\end{table*}

\begin{table*}[t]
\centering

\caption{\textbf{Encoder-block split sensitivity analysis of DeDP-KD with UNETR on BraTS 2020.}  
Each setting was evaluated under the fifteen acquisition states. The index $N_1$ denotes the last encoder block using General Prompts; subsequent blocks use Expert Prompts. The $P_G$ and $P_E$ columns indicate the corresponding encoder-block ranges. Prompt length is fixed at $L_p=5$. WT, TC and ET report means across 74 case-level Dice averages, each formed over the fifteen acquisition states. For each case, the three regional averages were then averaged with equal weight to obtain one overall Dice value. The final column reports the mean $\pm\,\mathrm{SD}_{\mathrm{case}}$ of these overall values across the 74 BraTS 2020 test cases, where $\mathrm{SD}_{\mathrm{case}}$ is the sample standard deviation across cases. Dice is reported as a percentage. Boldface and grey shading identify the selected default setting.}

\label{tab:ablation_stage_split}
\renewcommand{\arraystretch}{1.10}
\setlength{\tabcolsep}{10pt}
\begin{tabular}{c c c c c c c}
\toprule
$N_{1}$ & $P_G$ blocks & $P_E$ blocks & WT & TC & ET
& \shortstack{Mean\\($\pm\,\mathrm{SD}_{\mathrm{case}}$)} \\
\midrule
2  & 1--2  & 3--12  & 85.62 & 78.11 & 63.08 & 75.60$\pm$3.62 \\
4  & 1--4  & 5--12  & 86.37 & 79.06 & 64.79 & 76.74$\pm$3.29 \\
\rowcolor{gray!12}
6 \textit{(default)} & 1--6  & 7--12 & \textbf{86.53} & \textbf{79.27} & \textbf{65.14} & \textbf{76.98$\pm$3.21} \\
8  & 1--8  & 9--12  & 86.28 & 78.95 & 64.62 & 76.62$\pm$3.35 \\
10 & 1--10 & 11--12 & 85.94 & 78.53 & 63.86 & 76.11$\pm$3.48 \\
\bottomrule
\end{tabular}
\end{table*}

\begin{table*}[t]
\centering
\caption{\textbf{Knowledge distillation sensitivity analysis of DeDP-KD with UNETR on BraTS 2020.}
Each setting was evaluated under the fifteen acquisition states. In the top block (a), the distillation weight $\alpha$ is varied with fixed temperature $\tau=10$; in the bottom block (b), the temperature $\tau$ is varied with fixed weight $\alpha=0.4$. WT, TC and ET report means across 74 case-level Dice averages, each formed over the fifteen acquisition states. For each case, the three regional averages were then averaged with equal weight to obtain one overall Dice value. The final column reports the mean $\pm\,\mathrm{SD}_{\mathrm{case}}$ of these overall values across the 74 BraTS 2020 test cases, where $\mathrm{SD}_{\mathrm{case}}$ is the sample standard deviation across cases. Dice is reported as a percentage. Boldface and grey shading identify the selected default within each block.}

\label{tab:ablation_kd}
\renewcommand{\arraystretch}{1.12}
\setlength{\tabcolsep}{18pt}
\begin{tabular}{l c c c c}
\toprule
\textbf{Setting} & \textbf{WT} & \textbf{TC} & \textbf{ET}
& \shortstack{\textbf{Mean}\\($\pm\,\mathrm{SD}_{\mathrm{case}}$)} \\
\midrule
\multicolumn{5}{l}{\textit{(a) KD weight $\alpha$ ($\tau=10$)}} \\
$\alpha = 0.1$                 & 85.92 & 78.36 & 63.84 & 76.04 $\pm$ 3.46 \\
\rowcolor{gray!12}
$\alpha = 0.4$ \textit{(default)} & \textbf{86.53} & \textbf{79.27} & \textbf{65.14} & \textbf{76.98 $\pm$ 3.21} \\
$\alpha = 1.0$                 & 86.31 & 78.98 & 64.72 & 76.67 $\pm$ 3.32 \\
$\alpha = 5.0$                 & 85.41 & 77.62 & 62.83 & 75.29 $\pm$ 3.68 \\
\midrule
\multicolumn{5}{l}{\textit{(b) KD temperature $\tau$ ($\alpha=0.4$)}} \\
$\tau = 1$                    & 85.88 & 78.22 & 63.57 & 75.89 $\pm$ 3.52 \\
$\tau = 4$                    & 86.34 & 79.02 & 64.81 & 76.72 $\pm$ 3.28 \\
\rowcolor{gray!12}
$\tau = 10$ \textit{(default)} & \textbf{86.53} & \textbf{79.27} & \textbf{65.14} & \textbf{76.98 $\pm$ 3.21} \\
$\tau = 20$                   & 86.11 & 78.77 & 64.26 & 76.38 $\pm$ 3.41 \\
\bottomrule
\end{tabular}
\end{table*}

Depth allocation showed a similar trend. Assigning General Prompts to the first 2, 4, 6, 8 or 10 UNETR blocks yielded mean Dice values of $75.60\%$, $76.74\%$, $76.98\%$, $76.62\%$ and $76.11\%$, respectively. The midpoint split achieved the highest tested value. For Swin UNETR, General Prompts occupied stages 1--2 and Expert Prompts occupied stages 3--4, which was used for the reported configuration.

The knowledge-distillation sensitivity analysis showed a non-monotonic response across the tested parameter range. At $\tau=10$, $\alpha$ values of 0.1, 0.4, 1.0 and 5.0 yielded mean Dice values of $76.04\%$, $76.98\%$, $76.67\%$ and $75.29\%$, respectively. At $\alpha=0.4$, temperatures of 1, 4, 10 and 20 yielded $75.89\%$, $76.72\%$, $76.98\%$ and $76.38\%$. The selected configuration of $\alpha=0.4$ and $\tau=10$ achieved the highest tested value.

\begin{figure*}[t]
\centering
\includegraphics[width=\textwidth]{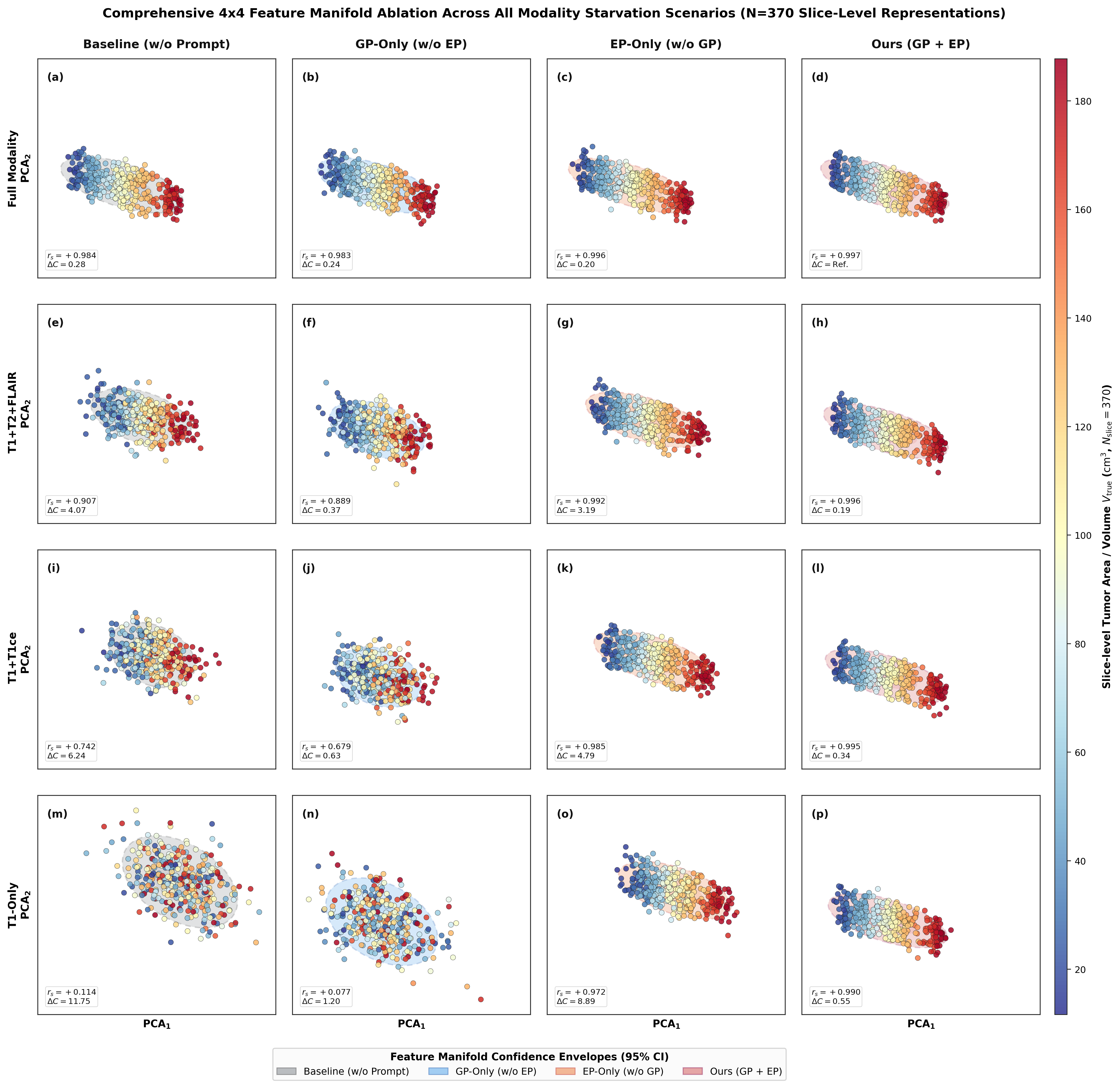}
\caption{\textbf{PCA analysis of latent decoder representations across prompt ablations and acquisition states.}
Rows correspond to complete input, T1+T2+FLAIR, T1+T1ce and T1-only input, and columns correspond to the frozen baseline, \(P_G\)-only, \(P_E\)-only and \(P_G+P_E\) configurations. Each panel contains 370 axial-slice representations obtained from 74 cases and coloured by the corresponding case-level reference WT volume, \(V_{\mathrm{true}}\), in \(\mathrm{cm}^{3}\). A single PCA model was fitted to the pooled set of 5,920 observations and applied unchanged to all panels. Ellipses show the 95\% covariance regions. Spearman's \(r_s\) measures the descriptive slice-level association between PC1 and \(V_{\mathrm{true}}\), while \(\Delta C\) denotes the two-dimensional centroid distance from the complete-sequence \(P_G+P_E\) reference.}
\label{fig:manifold_ablation}
\end{figure*}

To characterise representation changes descriptively, we projected a pooled set of 5,920 slice-level features from 74 BraTS 2020 cases onto the first two principal components (370 observations per panel across 16 panels; Fig.~\ref{fig:manifold_ablation}). Under T1-only input, the frozen baseline had a centroid displacement of $\Delta C=11.75$ from the complete-sequence reference and a descriptive slice-level Spearman association of $r_s=+0.114$ between PC1 and the repeated case-level WT volume. General Prompts reduced the displayed displacement to $\Delta C=1.20$, whereas Expert Prompts yielded $r_s=+0.972$. The combined configuration yielded $\Delta C=0.55$ and $r_s=+0.990$.

\begin{figure*}[t]
\centering
\includegraphics[width=0.7\textwidth]{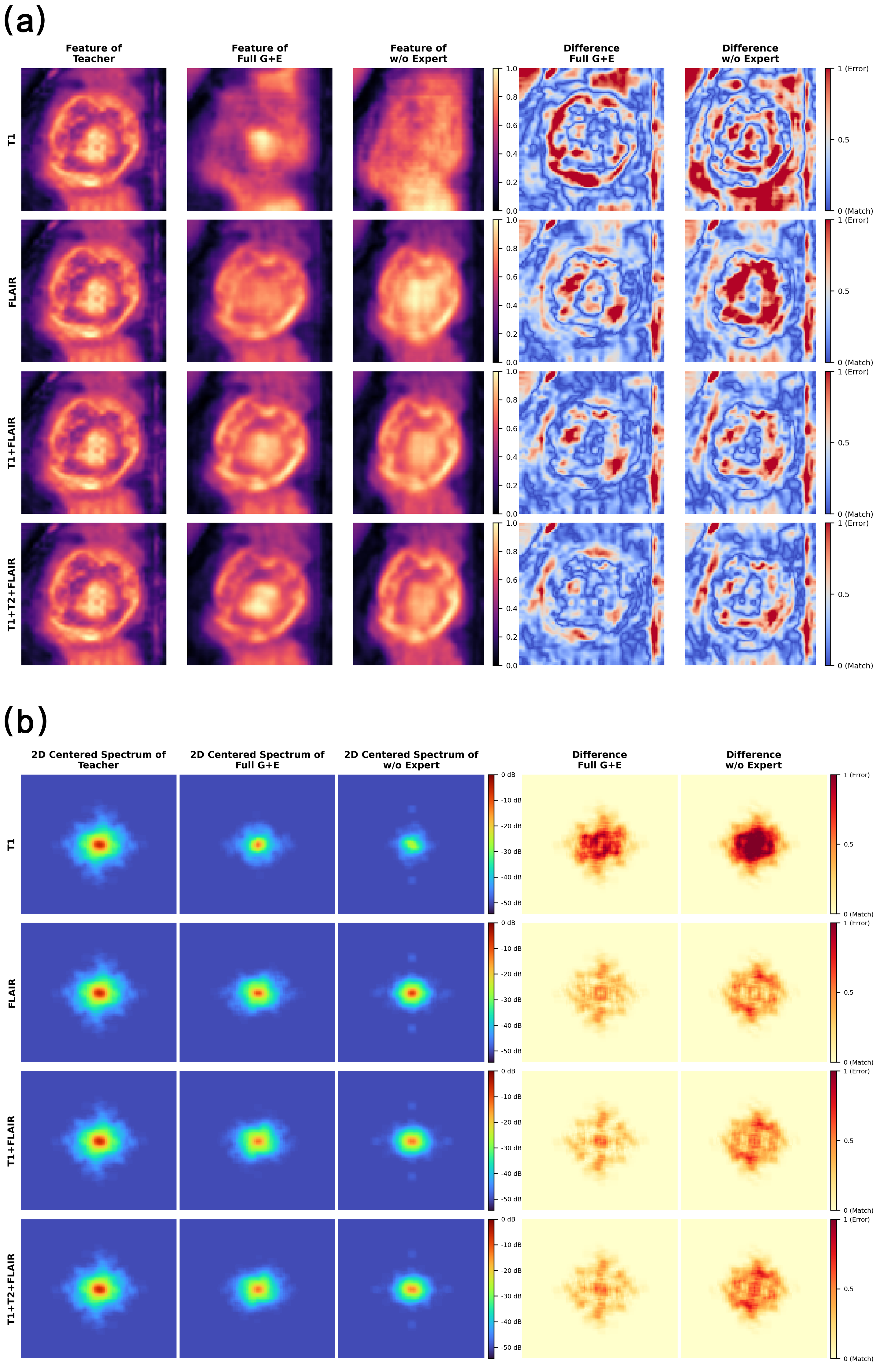}
\caption{\textbf{Spatial- and frequency-domain analysis of decoder features under missing-sequence conditions.}
One BraTS 2020 test case and one axial tumour-containing slice are held fixed across all comparisons. The complete-sequence teacher, the \(P_G+P_E\) student and the student without Expert Prompts are evaluated under T1-only, FLAIR-only, T1+FLAIR and T1+T2+FLAIR input.
\textbf{(a)} Channel-wise root-mean-square spatial feature-energy maps and their absolute residuals relative to the teacher.
\textbf{(b)} Corresponding centred two-dimensional Fourier power spectra in decibels and their absolute spectral residuals relative to the teacher. A common normalisation and display range is used across panels.}
\label{fig:spatial_freq_analysis}
\end{figure*}

Spatial and frequency-domain analyses provided additional characterisation of internal representations (Fig.~\ref{fig:spatial_freq_analysis}). In the examples shown, the complete configuration exhibited more spatially localised activations and greater high-frequency spectral power than either prompt ablation. Residual maps relative to the complete-sequence teacher were also reduced in selected regions.

\subsection{Tumour-volume agreement under missing-sequence conditions}
\label{subsec:clinical_volumetric_analysis}

\begin{figure*}[t]
\centering
\includegraphics[width=\textwidth]{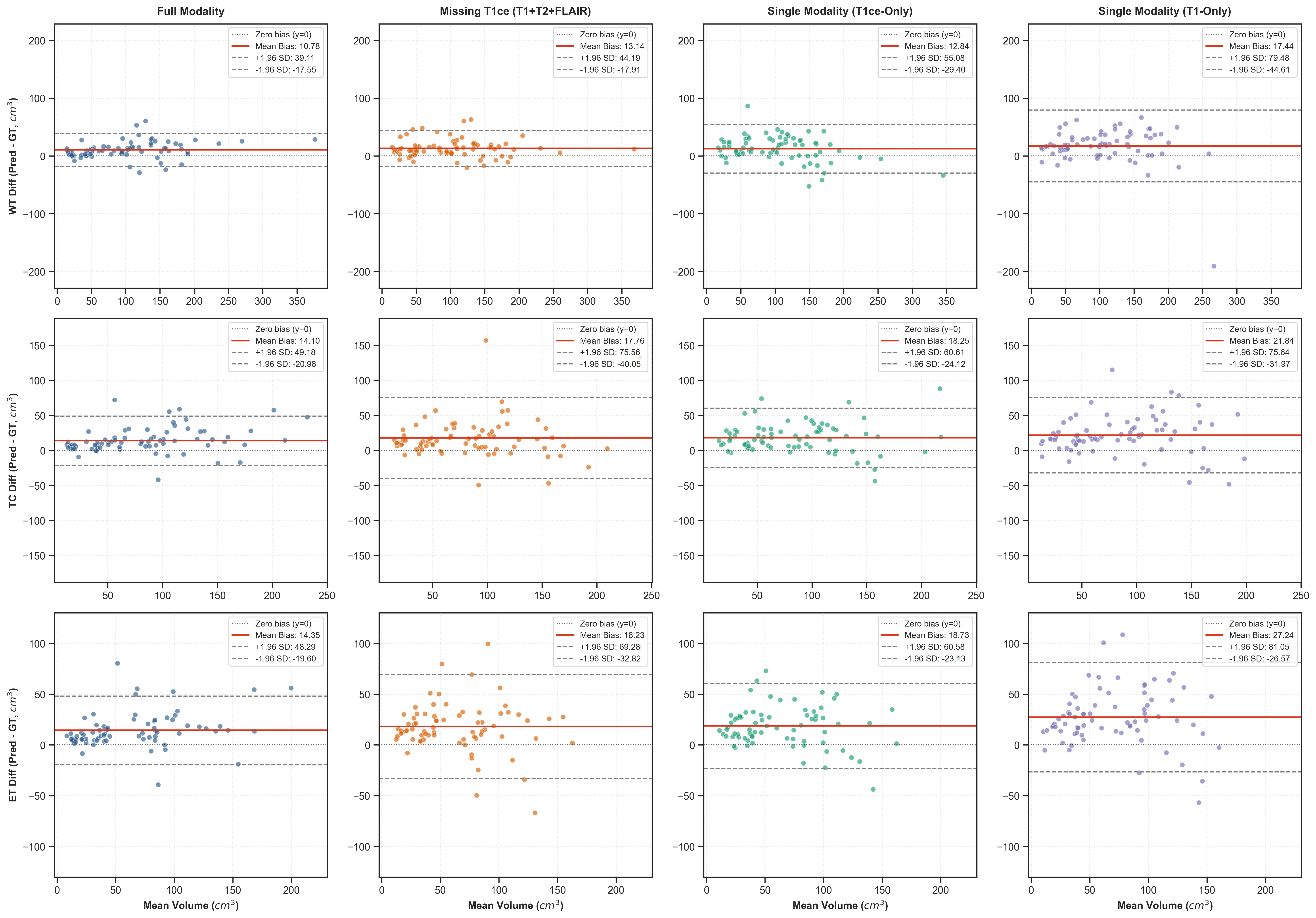}
\caption{\textbf{Bland--Altman analysis of tumour-volume agreement on the BraTS 2020 test set.}
Rows correspond to WT, TC and ET, and columns correspond to complete input, T1+T2+FLAIR, T1ce-only and T1-only input. Each point represents one of the 74 test cases. The horizontal axis shows the mean of the predicted and reference volumes, and the vertical axis shows the signed volume difference, defined as predicted minus reference volume, in \(\mathrm{cm}^{3}\). Solid red lines indicate the mean bias, grey dashed lines indicate the 95\% limits of agreement, calculated as the bias \(\pm 1.96\) standard deviations of the differences, and black dotted lines indicate zero difference.}
\label{fig:clinical_blandaltman}
\end{figure*}

\begin{figure*}[t]
\centering
\includegraphics[width=\textwidth]{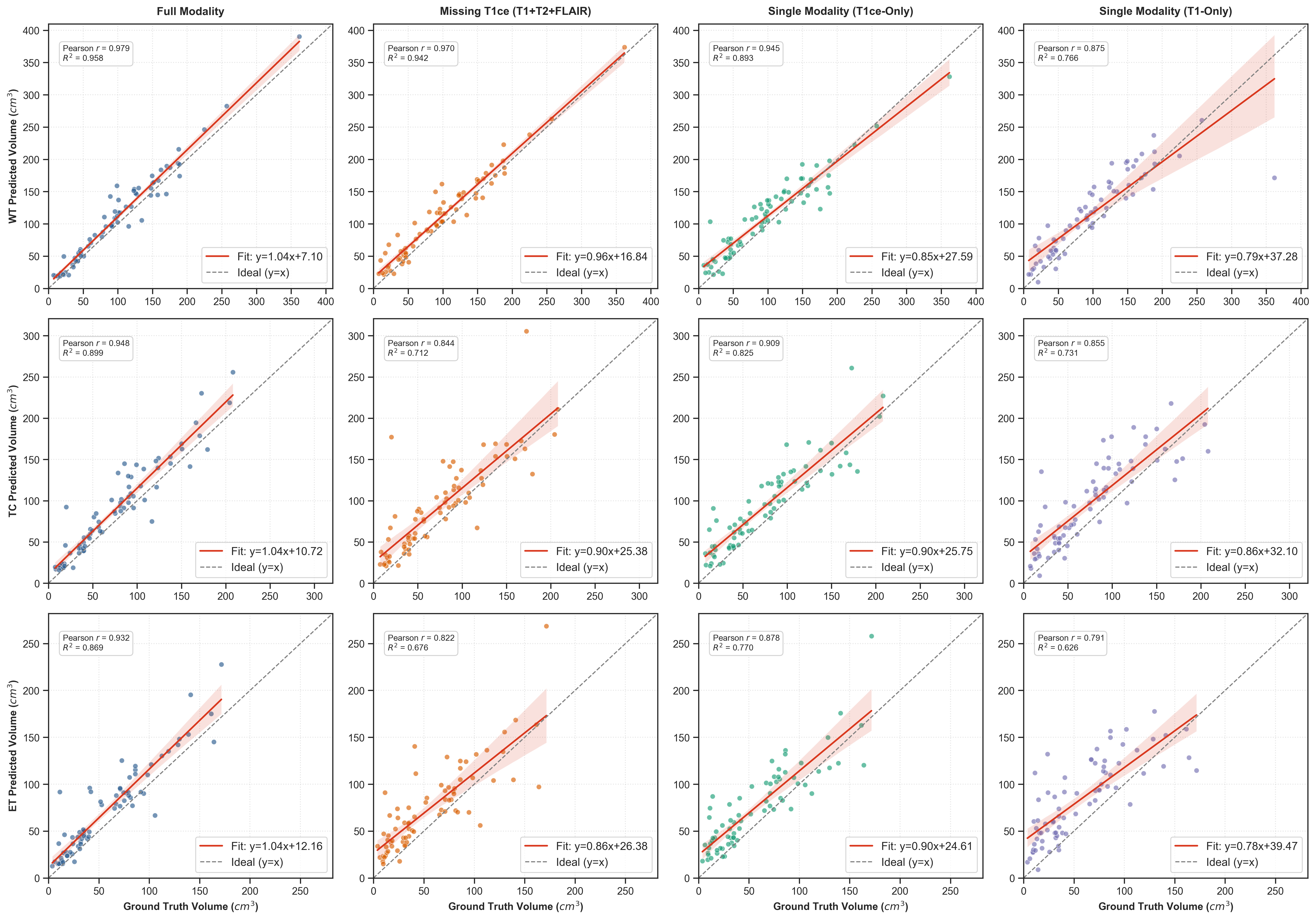}
\caption{\textbf{Regression analysis of predicted and reference tumour volumes on the BraTS 2020 test set.}
Rows correspond to WT, TC and ET, and columns correspond to complete input, T1+T2+FLAIR, T1ce-only and T1-only input. Each point represents one of the 74 test cases, with reference volume on the horizontal axis and predicted volume on the vertical axis. Solid red lines show the ordinary least-squares regression fits, shaded regions show pointwise 95\% confidence intervals for the fitted mean response estimated from 1,000 case-level bootstrap resamples, and black dashed lines show the identity line (\(y=x\)). Pearson's correlation coefficient (\(r\)) and the coefficient of determination (\(R^2\)) are reported in each panel.}
\label{fig:volume_regression}
\end{figure*}

Segmentation-derived WT, TC and ET volumes were compared with the reference volumes in 74 BraTS 2020 test cases using ordinary least-squares regression and Bland--Altman analysis (Figs.~\ref{fig:clinical_blandaltman} and~\ref{fig:volume_regression}). With complete four-sequence input, predicted and reference volumes showed strong linear associations for WT (\(r=0.979\), \(R^2=0.958\)), TC (\(r=0.948\), \(R^2=0.899\)) and ET (\(r=0.932\), \(R^2=0.869\)). The fitted slopes were 1.04 for all three regions. Nevertheless, the Bland--Altman mean differences remained positive at 10.78, 14.10 and 14.35~\(\mathrm{cm}^3\), respectively, showing that high correlation coexisted with systematic volume overestimation.

The effect of sequence removal was region dependent. For WT, the T1+T2+FLAIR state retained a stronger volume association than T1ce alone (\(R^2=0.942\) versus \(0.893\)) and produced narrower 95\% limits of
agreement (\(-17.91\) to \(44.19~\mathrm{cm}^3\) versus \(-29.40\) to \(55.08~\mathrm{cm}^3\)). The opposite pattern was observed for TC and ET. T1ce-only input yielded higher \(R^2\) values than T1+T2+FLAIR for TC (\(0.825\) versus \(0.712\)) and ET (\(0.770\) versus \(0.676\)). The corresponding limits of agreement were also narrower with T1ce-only input for TC (\(-24.12\) to \(60.61~\mathrm{cm}^3\) versus \(-40.05\) to \(75.56~\mathrm{cm}^3\)) and ET (\(-23.13\) to \(60.58~\mathrm{cm}^3\) versus \(-32.82\) to \(69.28~\mathrm{cm}^3\)). Thus, volumetric performance depended on the identity of the retained sequence rather than simply the number of available sequences.

Under T1-only input, volume association declined to \(R^2=0.766\), \(0.731\) and \(0.626\) for WT, TC and ET, respectively. The corresponding regression slopes decreased to \(0.79\), \(0.86\) and \(0.78\), with positive intercepts of 37.28, 32.10 and 39.47~\(\mathrm{cm}^3\). Mean biases increased to 17.44, 21.84 and 27.24~\(\mathrm{cm}^3\), and the 95\% limits of agreement widened to \(-44.61\) to \(79.48~\mathrm{cm}^3\), \(-31.97\) to \(75.64~\mathrm{cm}^3\) and \(-26.57\) to \(81.05~\mathrm{cm}^3\), respectively. For ET, the mean case-level relative volume difference increased from \(+29.6\%\) with complete input to \(+40.6\%\) after T1ce removal and \(+51.8\%\) with T1 alone. Collectively, model-derived volumes retained substantial between-case associations in several missing-sequence states, but calibration and case-level agreement deteriorated in an acquisition-state- and region-dependent manner, particularly for ET when T1ce was unavailable.

\subsection{Accuracy--efficiency trade-offs across backbones}
\label{subsec:computational_results}

\begin{figure*}[t]
\centering
\includegraphics[width=0.6\textwidth]{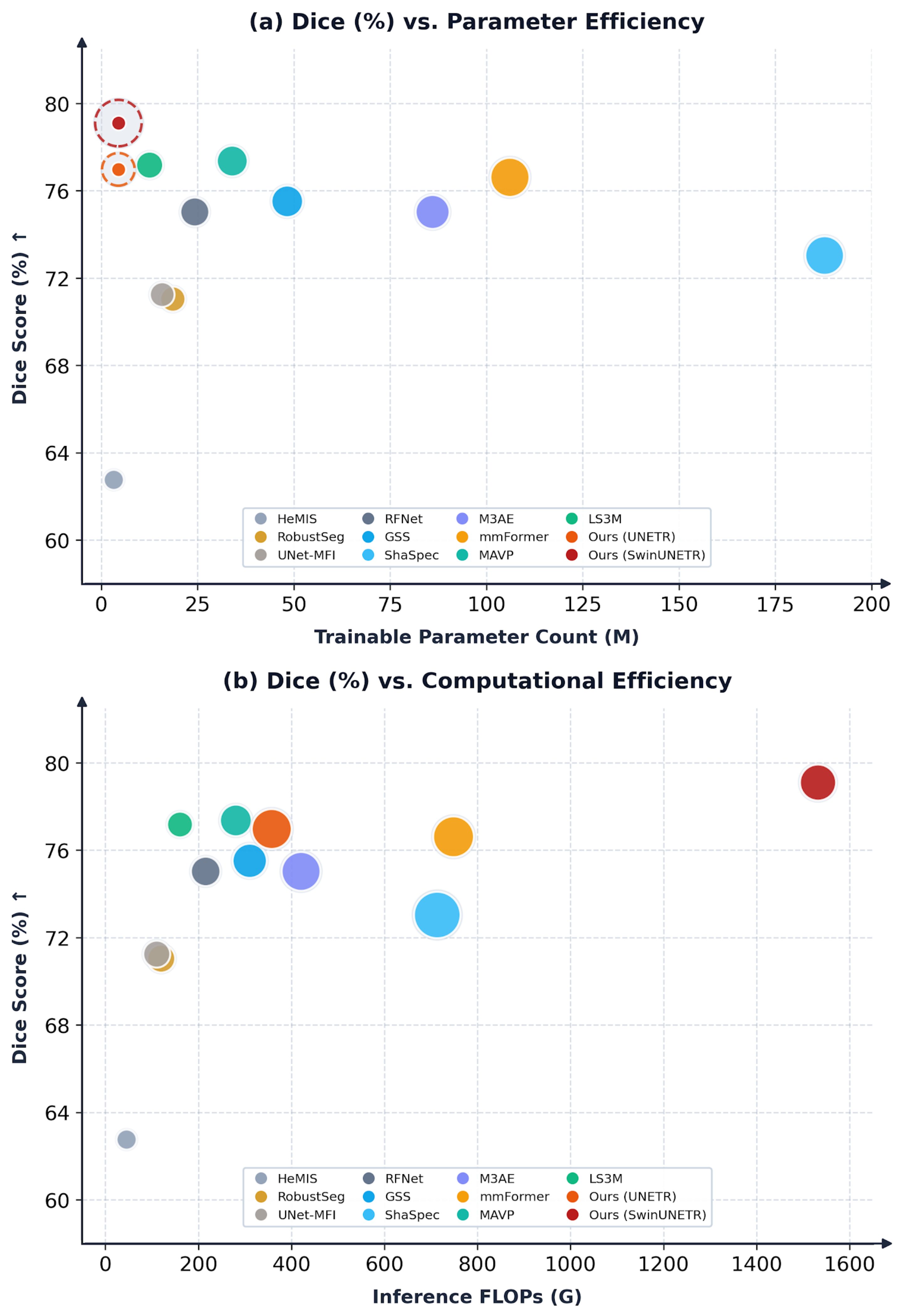}
\caption{\textbf{Accuracy--efficiency trade-offs across model configurations.}
Mean Dice is averaged equally across WT, TC and ET and across all fifteen acquisition states.
\textbf{(a)} Mean Dice versus the number of trainable parameters.
\textbf{(b)} Mean Dice versus inference cost in GFLOPs. For the two DeDP-KD backbones, GFLOPs are measured using one four-channel \(128\times128\times128\) input at batch size one. External computational values were taken from the cited publications or official implementations and may reflect different profiling settings; cross-method comparisons are therefore descriptive. Marker area is proportional to the total parameter count.}
\label{fig:param_efficiency}
\end{figure*}

We compared BraTS 2020 mean Dice with trainable parameter count and inference cost (Fig.~\ref{fig:param_efficiency}). UNETR updated 4.45 million of its 96.06 million parameters ($4.63\%$) and achieved a mean Dice of $76.98\%$ at 355 GFLOPs. Swin UNETR updated 54.14 million parameters ($86.95\%$) and achieved $79.10\%$ at 1530 GFLOPs. These operating points describe higher segmentation performance at greater trainable-parameter and computational cost.

\section{Discussion}
\label{sec:discussion}

The principal finding of this study is that DeDP-KD allowed existing Transformer segmenters to generate whole tumour (WT), tumour core (TC) and enhancing tumour (ET) predictions across all fifteen acquisition states with one student model. Across BraTS 2015, 2018 and 2020, the Swin UNETR implementation achieved the highest mean Dice when averaged across acquisition states and regions among the compared methods. The UNETR evaluations showed the same ordering across the three BraTS editions. The complete configuration achieved the best overall combination of overlap, sensitivity and boundary localisation across the tested states. WT performance was comparatively stable when FLAIR was retained, whereas ET performance depended most strongly on the available sequence evidence. These findings show that sequence availability can be incorporated as a conditioning variable within a common segmentation model while the definitions of WT, TC and ET remain unchanged.

The regional performance pattern is consistent with the radiographic information provided by the four sequences. Gadolinium enhancement on T1ce reflects leakage through a disrupted blood--brain barrier and increased permeability of the tumour microvasculature, providing the most direct imaging evidence for ET \citep{upadhyay2011conventional}. Because ET is part of TC, this enhancement signal also contributes strongly to TC delineation. The necrotic and non-enhancing components of TC are better represented by complementary tissue contrasts. FLAIR suppresses cerebrospinal fluid and highlights T2 hyperintensity associated with increased tissue water. This hyperintensity may reflect vasogenic oedema, infiltrative tumour, gliosis or treatment-related change. WT therefore denotes a broad radiographic abnormality containing multiple tissue components \citep{bakas2017tcga,upadhyay2011conventional}. The stronger results obtained with complete input are consistent with the complementary anatomical, enhancement-sensitive and water-sensitive information provided by the four sequences. The agreement between these radiological roles and the observed regional rankings provides a clinically interpretable account of the multimodal results.

The clinical relevance of these regions follows from their distinct radiographic definitions. Residual contrast-enhancing tumour volume after glioblastoma resection has independent prognostic value \citep{ellingson2018residual}. In postoperative radiotherapy, the resection cavity and residual enhancing tumour form the principal imaging basis for gross tumour volume delineation \citep{niyazi2023estro}. Serial changes in enhancing disease contribute to response assessment. T2 and FLAIR abnormalities remain relevant in gliomas with a predominantly non-enhancing component and in selected treatment settings \citep{wen2023rano2}. MRI-localized biopsies have identified neoplastic cells beyond the enhancing margin, consistent with gradual transitions between tumour, infiltrated brain tissue, oedema and treatment-related change \citep{gill2014mri}. WT, TC and ET therefore quantify radiographic compartments whose interpretation is integrated with histomolecular classification, functional anatomy, treatment history and the source images \citep{weller2021eano,niyazi2023estro}. In this workflow, the prediction can serve as an editable starting contour for expert review during preoperative planning, radiotherapy target delineation and serial measurement.

The component experiments clarify how DeDP-KD adapts to the unequal evidence requirements of WT, TC and ET. Previous missing-modality methods pool features from observed sequences, separate shared and modality-specific representations, reconstruct absent information or transfer predictions from a teacher receiving all four sequences \citep{havaei2016hemis,liu2023m3ae,wei2023mmanet}. Prompt-based methods encode sequence availability through learned visual or state-dependent prompts \citep{qiu2023modal,mao2026pdformer}. DeDP-KD combines conditioning shared across acquisition states with prompts selected from the known sequence availability mask. On BraTS 2020, General Prompts alone raised the three-region mean Dice for UNETR from 69.52\% to 70.23\%. Expert Prompts alone raised it to 72.92\%, and the two prompt families together reached 74.76\%. The complete configuration reached 76.98\%. The larger contribution of Expert Prompts, particularly for ET, indicates that adapting to the sequence evidence retained in each examination is central to missing-modality compensation. The best-performing depth allocation placed General Prompts in earlier blocks and Expert Prompts in deeper blocks. This ordering is consistent with establishing shared anatomical context before sequence-dependent tumour interpretation. Under T1-only input, General Prompts reduced the centroid distance to the complete-input representation from 11.75 to 1.20. Expert Prompts increased the descriptive Spearman correlation between the first principal component and WT volume from 0.114 to 0.972. Together, the prompts achieved a centroid distance of 0.55 and a correlation of 0.990. These analyses support complementary roles in cross-state alignment and the organisation of information related to WT volume.

In the BraTS 2020 UNETR ablation, response distillation alone increased mean Dice from 69.52\% to 71.44\% and reduced HD95 from 17.83 to 14.49~$\mathrm{mm}$. When added to both prompt families, it increased mean Dice from 74.76\% to 76.14\% and reduced HD95 from 13.18 to 10.27~$\mathrm{mm}$. Region Adaptor Heads increased mean sensitivity from 70.69\% to 74.13\% when used alone and from 77.49\% to 80.20\% when combined with dual prompting. The complete configuration achieved 76.98\% mean Dice, 81.40\% sensitivity and 8.73~$\mathrm{mm}$ HD95. These effects assign distinct roles to the training signals. Prompting adapts the representation to the available sequence evidence. Response distillation transfers the predictive distribution learned from all four sequences. Regional supervision strengthens detection of the three target compartments.

The unified design also has an operational consequence. One student model covers all fifteen acquisition states, reducing the number of checkpoints, validation paths and maintenance cycles required when sequence availability varies. In the UNETR implementation, 4.45 million of 96.06 million parameters were updated, corresponding to 4.63\% of the total model parameters. Swin UNETR required updating 86.95\% of its parameters. On BraTS 2020, UNETR achieved 76.98\% mean Dice at 355 GFLOPs, whereas Swin UNETR achieved 79.10\% at 1530 GFLOPs. These operating points provide different balances between parameter-efficient adaptation, segmentation accuracy and inference cost. Adaptive Bias Modulation adds prompt-derived biases to the inputs of the key and value projections without appending tokens. This preserves the number and spatial arrangement of image tokens and the spatial decoding path. The teacher and Region Adaptor Heads operate only during training, leaving one shared multiclass output for inference. The operational benefit lies in reducing the model-version and adaptation burden across acquisition states, while inference requirements remain dependent on the selected backbone.

The volume analyses add a measurement perspective that overlap scores cannot provide. Under complete input, predicted and reference volumes showed strong linear associations across cases. The coefficients of determination were 0.958, 0.899 and 0.869 for WT, TC and ET, respectively. Correlation describes co-variation, whereas agreement analysis evaluates the closeness of individual measurements \citep{bland1986agreement}. Bland--Altman analysis showed positive mean differences of 10.78, 14.10 and 14.35~$\mathrm{cm^3}$ for WT, TC and ET, respectively, indicating a systematic tendency to overestimate volume. With the signed difference defined as predicted volume minus reference volume, the volume added by false-positive regions exceeded the volume missed by false-negative regions on average. Aggregate volume differences cannot localise the source of this excess. It may arise from extension of the contour beyond the reference boundary, isolated false-positive regions or both \citep{taha2015metrics}. Quantitative review should therefore consider volume agreement together with overlap and boundary localisation.

Sequence removal altered volume agreement in a region-specific pattern. The combination of native T1, T2 and FLAIR provided stronger WT volume association and closer agreement than T1ce alone, whereas T1ce provided stronger TC and ET volume association than the native sequence combination. Removing T1ce required the model to infer an enhancement-defined target from indirect structural correlates. The error increased further when only T1 was available because neither direct enhancement nor the broad T2 and FLAIR abnormality was present. The relative ET volume difference increased from +29.6\% with complete input to +40.6\% without T1ce and +51.8\% with T1 alone. If the sequence set changes between examinations, the observed interval volume difference can contain both biological change and a measurement shift caused by the imaging evidence available to the model. Serial measurements are most interpretable when the acquisition state remains consistent. The Response Assessment in Neuro-Oncology 2.0 (RANO 2.0) criteria support volumetric assessment when the measurement method is prespecified and applied consistently \citep{wen2023rano2}. Displaying the acquisition state alongside each contour and volume provides a simple quality-control cue when measurements are reviewed over time.

The T1ce omission results provide a basis for prospective evaluation of surveillance with reduced gadolinium exposure. Native T1, T2 and FLAIR retained information associated with ET location, but they could not directly depict the vascular permeability that produces gadolinium enhancement. When T1ce is unavailable, the ET output is an inferred target based on indirect structural evidence. These predictions could be evaluated as an interim quantitative aid between planned or clinically indicated T1ce examinations, with T1ce obtained for examinations that meet prespecified clinical or imaging criteria. The relevant endpoints are sensitivity to small enhancing foci, agreement of serial ET volumes and the effect of sequence availability on longitudinal interpretation \citep{wamelink2024brain,wen2023rano2}.

Taken together, DeDP-KD is a training and conditioning framework for multimodal segmentation with missing inputs. Glioma MRI provides a clinically important test case for this framework. The formulation can be integrated with existing Transformer segmenters by conditioning a student model on known input availability. The common WT, TC and ET output space keeps the generated contours interpretable within preoperative planning, radiotherapy delineation and longitudinal review. The same formulation can be adapted to other diseases and imaging modalities when input availability is known, target definitions are stable and cases with all required inputs are available for teacher training. The present evidence comes from internally held-out BraTS cases with controlled sequence deletion. Prospective multicentre studies using naturally incomplete scans and postoperative and longitudinal examinations should assess repeatability, sensitivity to small enhancing foci and longitudinal volume agreement while quantifying the effect of reduced gadolinium exposure.

\section{Conclusion}
\label{sec:conclusion}
This study shows that incomplete multimodal glioma segmentation can be formulated as one conditioned inference problem rather than fifteen separate models. A single student predicted WT, TC and ET across all fifteen acquisition states under systematic sequence deletion, with mean Dice values of 76.98\% for UNETR and 79.10\% for Swin UNETR on BraTS 2020. A notable finding was that sequence loss affected tumour regions unequally. WT remained comparatively stable when FLAIR was available, whereas ET depended most strongly on T1ce. The native T1, T2 and FLAIR combination also provided closer WT volume agreement than T1ce alone. Expert Prompts contributed more than General Prompts, particularly for ET, while response distillation and regional supervision further improved overlap, sensitivity and boundary localisation. These findings support prospective evaluation of segmentation without T1ce as an interim aid for surveillance, but naturally incomplete multicentre scans and longitudinal clinical use require prospective validation.

\section*{Declaration of Competing Interest}
The authors declare that they have no known competing financial interests or personal relationships that could have appeared to influence the work reported in this paper.

\section*{Data Availability}
All MRI data analysed in this study were obtained from existing third-party resources; no new patient imaging data were collected. We used the training cohorts of the Multimodal Brain Tumor Segmentation (BraTS) 2015, 2018 and 2020 challenges. The BraTS 2015 release is indexed in the official BraTS challenge archive (\url{https://www.med.upenn.edu/cbica/brats/}) and is described in the original BraTS benchmark paper \citep{menze2015brats}. The BraTS 2018 and BraTS 2020 datasets are available from the official Center for Biomedical Image Computing and Analytics challenge portals at \url{https://www.med.upenn.edu/cbica/brats2018/data.html} and \url{https://www.med.upenn.edu/cbica/brats2020/data.html}, respectively, subject to registration and the data-use conditions specified by the data providers. The composition, annotation and curation of these BraTS datasets are described in the corresponding benchmark and challenge publications \citep{menze2015brats,bakas2017tcga,bakas2018identifying}. The associated expert segmentation-label collections for the pre-operative TCGA-GBM and TCGA-LGG scans are available from The Cancer Imaging Archive under \url{https://doi.org/10.7937/K9/TCIA.2017.KLXWJJ1Q} and \url{https://doi.org/10.7937/K9/TCIA.2017.GJQ7R0EF}, respectively \citep{bakas2017tcgagbm,bakas2017tcgalgg}. The original imaging data and annotations should be obtained directly from the respective repositories under their applicable access and reuse conditions.

\section*{Code Availability}
Training and inference code, environment specifications, split lists, configuration files and checkpoints are available at \url{https://github.com/Kinetics-JOJO/DeDP-KD}.

\section*{Funding}
The Collaborative Research Fund (Project No. C5082-25E) and General Research Fund (Project No. 15101422) supported this study. The Research Grants Council of the Hong Kong Special Administrative Region, P. R. China, awarded both grants. An internal grant (P0051278) from The Hong Kong Polytechnic University provided additional support.

\section*{CRediT Authorship Contribution Statement}
\textbf{Hongzhao Chen:} Conceptualization, Methodology, Software, Data curation, Formal analysis, Investigation, Visualization, Writing -- original draft, Writing -- review and editing. \textbf{Hexiao Ding:} Conceptualization, Methodology, Software, Validation, Formal analysis, Visualization, Writing -- original draft, Writing -- review and editing. \textbf{Jing Lan:} Conceptualization, Methodology, Software, Validation, Data curation, Visualization, Writing -- original draft, Writing -- review and editing. \textbf{Yufeng Jiang:} Methodology, Software, Validation, Writing -- review and editing. \textbf{Yunlin Mao:} Methodology, Validation, Writing -- review and editing. \textbf{Jing Wang:} Investigation, Validation, Writing -- review and editing. \textbf{Peilin Wang:} Investigation, Validation. \textbf{Zhichun Li:} Software, Investigation, Validation. \textbf{Nga Chun Ng:} Validation, Writing -- review and editing. \textbf{Gwing Kei Yip:} Validation, Writing -- review and editing. \textbf{Kate Inyoung Oh:} Validation, Writing -- review and editing. \textbf{Liang-Ting Lin:} Methodology, Validation, Writing -- review and editing. \textbf{Jing Cai:} Resources, Writing -- review and editing. \textbf{Jung Sun Yoo:} Conceptualization, Methodology, Supervision, Project administration, Funding acquisition, Writing -- review and editing.

\section*{Acknowledgements}
We acknowledge the organizers of the Multimodal Brain Tumor Segmentation (BraTS) challenges and the Center for Biomedical Image Computing and Analytics (CBICA) for providing access to the 2015, 2018, and 2020 datasets. We also thank The Cancer Imaging Archive (TCIA) and the clinical experts involved in curating the TCGA-GBM and TCGA-LGG resources, which were indispensable for this study.

% Embedded bibliography keeps arXiv compilation independent of BibTeX.
\bibliographystyle{plainnat}
\bibliography{references}

\end{document}